\documentclass[aps,onecolumn,nofootinbib,groupedaddress,superscriptaddress,longbibliography,notitlepage]{revtex4-2}

\usepackage{amsmath,amssymb}
\usepackage[normalem]{ulem}
\usepackage{graphicx}
\usepackage{multirow}
\usepackage{mathtools}
\usepackage{dsfont}
\usepackage{amsfonts}
\usepackage{xcolor}
\usepackage{url}
\usepackage{verbatim} 

\usepackage[colorlinks=true,linkcolor=teal,citecolor=teal,urlcolor=teal,hypertexnames=true]{hyperref}

\def\ba#1\ea{\begin{align}#1\end{align}}
\def\bg#1\eg{\begin{gather}#1\end{gather}}
\def\bpm{\begin{pmatrix}}
\def\epm{\end{pmatrix}}

\newcommand{\bs}{\boldsymbol{s}}

\newcommand{\bk}{\boldsymbol{k}}

\newcommand{\bq}{\boldsymbol{q}}
\newcommand{\bd}{\boldsymbol{d}}
\newcommand{\bv}{\boldsymbol{v}}

\newcommand{\ket}[1]{|#1\rangle}
\newcommand{\bra}[1]{\langle#1|}

\makeatletter
\renewcommand{\frontmatter@thefootnote}{%
  \ifcase\value{\@mpfn}\relax
  \or\ensuremath{\dagger}%
  \or\ensuremath{*}%
  \else\@fnsymbol{\value{\@mpfn}}%
  \fi
}
\makeatother

\newcommand{\correspondencenote}{%
  To whom correspondence should be addressed: \texttt{bahl@illinois.edu} or \texttt{hughest@illinois.edu}.%
}

\begin{document}

\title{Spin--position locking in a reciprocal non-Hermitian system}

\author{Shashwat Chakraborty}
\thanks{These authors contributed equally.}
\affiliation{Department of Physics and Anthony J. Leggett Institute for Condensed Matter Theory, University of Illinois Urbana-Champaign, Urbana, Illinois 61801, USA}

\author{Samuel Panjwani}
\thanks{These authors contributed equally.}
\affiliation{Department of Mechanical Science and Engineering, University of Illinois Urbana-Champaign, Urbana, Illinois 61801, USA}

\author{Yoonseok Hwang}
\thanks{These authors contributed equally.}
\affiliation{Department of Physics and Anthony J. Leggett Institute for Condensed Matter Theory, University of Illinois Urbana-Champaign, Urbana, Illinois 61801, USA}
\affiliation{Blackett Laboratory, Imperial College London, London SW7 2AZ, United Kingdom}

\author{Gaurav Bahl}
\thanks{\correspondencenote}
\affiliation{Department of Mechanical Science and Engineering, University of Illinois Urbana-Champaign, Urbana, Illinois 61801, USA}

\author{Taylor L. Hughes}
\thanks{\correspondencenote}
\affiliation{Department of Physics and Anthony J. Leggett Institute for Condensed Matter Theory, University of Illinois Urbana-Champaign, Urbana, Illinois 61801, USA}


\begin{abstract}
Internal degrees of freedom such as spin, valley, and orbital provide distinct channels for encoding and manipulating information in solid-state systems.
In Hermitian settings, this control is usually achieved by carefully designing bands or applying external fields.
Here, we show that a reciprocal non-Hermitian system can map distinct internal sectors onto spatially resolved outputs.
We experimentally realize this effect in a topolectrical circuit that implements a commuting-spin Rashba (CSR) model.
The mechanism originates from the mixed charge--spin anomaly of the Hermitian CSR model.
A local charge-like drive excites the commuting spin sectors, which the non-Hermitian skin effect routes to distinct corners. 
We term this one-to-one correspondence between the spin sector and its localization corner spin--position locking.
In our topolectrical circuit, the resulting spatially separated, spin-resolved corner responses provide an experimental manifestation of the mixed anomaly through real-space demultiplexing. 
Additionally, we extend the CSR model to an arbitrary number of mutually commuting internal degrees of freedom with independently prescribed routing directions, establishing a design principle for reciprocal non-Hermitian demultiplexers and demonstrating its application to pattern recognition using a passive circuit.
\end{abstract}

\maketitle

\section{Introduction}
In solid-state systems, spin, valley, and orbital degrees of freedom provide natural internal channels for encoding and manipulating information.
However, many promising applications in spintronics, filtering, and information processing rely on spatially resolving separating these internal components~\cite{vzutic2004spintronics,manchon2015new,soumyanarayanan2016emergent,sinova2015spin}.
Existing approaches to spatially resolve these degrees of freedom include symmetry breaking, external fields, spin-orbit-coupled band structures, or topological boundary modes~\cite{bychkov1984properties,bychkov1984oscillatory,dresselhaus1955spin,winkler2003spin,kane2005quantum,bernevig2006quantum,hasan2010colloquium,qi2010topological}.
These mechanisms, however, remain closely tied to equilibrium band structure and boundary-state engineering.

Here we demonstrate that non-Hermiticity offers a qualitatively different route to spatial demultiplexing.
By reshaping both the spectrum and the eigenstates through gain and loss, non-Hermiticity can generate transport and amplification phenomena that have no direct Hermitian analog~\cite{non_hermitian_topology,TFT_NH_systems}.
The most prominent example is the non-Hermitian skin effect (NHSE), in which an extensive number of modes accumulates on the boundary of a system~\cite{HatanoNelson1996,YaoWang2018,LeeThomale2019,OkumaKawabataShiozakiSato2020,ZhangYangFang2020,YokomizoMurakami2019,LinTaiLiLee2023}.
The paradigm model for the NHSE is the 1D Hatano-Nelson chain~\cite{HatanoNelson1996}, which exemplifies that the NHSE is a manifestation of a bulk current arising from an uncompensated $U(1)$ anomaly of a 1D chiral mode~\cite{LeeAhnZhouVishwanath2019}.
More generally, non-Hermiticity can stabilize \emph{anomalous dynamics} that, in Hermitian lattice model settings, would either be disallowed by Nielsen-Ninomiya-type doubling theorems, or be tied to the boundary of a higher-dimensional topological system~\cite{LeeAhnZhouVishwanath2019,SongYaoWang2019,BesshoSato2021,KunstEdvardssonBudichBergholtz2018,LiLeeGong2020,BorgniaKruchkovSlager2020}.
In this sense, non-Hermiticity provides a way to circumvent the Hermitian dynamics prescribed by Nielsen-Ninomiya doubling theorems, and we will leverage this to spatially demultiplex internal degrees of freedom.

To this end, a particularly important recent development has been the recognition that non-Hermitian transport can remain prevalent even in reciprocal systems.
Experimental demonstrations in photonic, acoustic, mechanical, and topolectrical platforms have shown that gain-loss engineering can produce funneling, reciprocal skin effects, and higher-rank momentum-resolved boundary accumulation~\cite{WeidemannKremerHelbigHofmannStegmaierGreiterThomaleSzameit2020,HuZhangZhangZhengXiongYueWangXuChengLiuChristensen2021,Schomerus2020,Hofmann2020,Lee2018TopolectricalCircuits,zhu2023higher}.
These works highlighted that, in non-Hermitian systems, signals can accumulate at specific edges or corners set by the lattice structure and boundary geometry, even in reciprocal settings.
This naturally raises an important question: can one harness non-Hermitian transport to selectively filter distinct internal degrees of freedom of a reciprocal system?

In this work, we answer this question affirmatively by utilizing a model having well-defined spin and spin conservation.
Here, by spin we do not mean literal spin, and throughout this work, we use spin as a general term to refer to internal degrees of freedom of any kind.
The key observation is that if, instead of a $U(1)$-charge anomaly, the Hermitian model generates modes having a mixed anomaly involving charge and spin, then adding an imaginary mass term makes uncompensated anomalous dynamics realizable in the non-Hermitian setting.
Specifically, here we will study a non-Hermitian commuting-spin Rashba (CSR) lattice model.
The Hermitian piece of this model realizes a conserved-spin analog of Rashba spin-momentum locking and generates a charge-spin mixed anomaly in a low-energy patch of the Brillouin zone (BZ) that is compensated by low-energy modes in other patches of the BZ~\cite{hwang2026spin}.
The anti-Hermitian piece that we introduce to this model isolates an anomalous momentum patch, i.e., a neighborhood of the least-damped momentum in the BZ, to govern the long-time dynamics, while the compensating patches are quickly damped.
As a result, we will see that in each spin sector, the dynamics exhibit a directed current.
This anomalous bulk current will generate a spin-resolved NHSE in open boundaries, where different spin components accumulate at different edges or corners of the sample.
This anomalous bulk current generates a spin-resolved NHSE under open boundary conditions, with different spin components accumulating at different edges or corners of the sample.
By analogy with spin--momentum locking in the Hermitian CSR model, we call this correspondence between the spin sector and boundary location spin--position locking. 
Moreover, the boundary response does not require nonreciprocal hopping because the underlying mixed charge--spin anomaly is compatible with time-reversal symmetry.

In addition to the theoretical predictions, we demonstrate this mechanism experimentally in a topolectrical circuit.
In particular, we observe the resulting spin-selective boundary accumulation through impedance spectroscopy and phase-controlled local driving.
We show that, as predicted, different spin excitations are funneled to different corners of a finite lattice, thereby directly demonstrating the reciprocal filtering of internal modes.
Our results establish topolectrical circuits as a programmable platform for spin-resolved reciprocal non-Hermitian transport and identify the commuting spin structure as a natural setting for spin/channel-selective routing and demultiplexing.
Furthermore, we propose and simulate a CSR-inspired circuit architecture that reliably performs pattern recognition.
In short, we have identified a route to leverage anomalous dynamics to demultiplex internal degrees of freedom without non-reciprocal couplings.

\section{Commuting-spin Rashba Model and spin-resolved corner accumulation}
We now specialize to a concrete four-component realization of the CSR model, in which the commuting spin structure can be made explicit.
We consider two mutually commuting spin operators $S_X$ and $S_Y$, i.e., $[S_X,S_Y]=0$, a convenient representation of which is given by:
$S_X = \tau_0\otimes \sigma_y, \, S_Y = \tau_z \otimes \sigma_y$, where $\sigma_a, \, \tau_b$ are Pauli matrices.
For this choice, the Hermitian CSR Hamiltonian takes the following form~\cite{hwang2026spin}:
\begin{equation}
H_0(\bk) = k_x \, S_Y - k_y \, S_X.
\label{eq:H0csr_full}
\end{equation}
Since $S_X$ and $S_Y$ commute, the Hamiltonian can be diagonalized in the simultaneous eigenbasis $\ket{\chi_{s_X,s_Y}}$, with $s_X, s_Y = \pm 1$.
For our choice of basis, the four spin eigenvectors are given by:
\begin{equation}
\ket{\chi_{++}} = \frac{1}{\sqrt2} (1,i,0,0)^T,
\qquad
\ket{\chi_{--}} = \frac{1}{\sqrt2} (1,-i,0,0)^T,
\end{equation}
\begin{equation}
\ket{\chi_{+-}} = \frac{1}{\sqrt2} (0,0,1,i)^T,
\qquad
\ket{\chi_{-+}} = \frac{1}{\sqrt2} (0,0,1,-i)^T.
\end{equation}
In this basis, the dispersion in each spin sector, labeled by $(s_X,s_Y)$ is given by:
\begin{equation}
E_{(s_X,s_Y)}(\bk) = s_Y k_x - s_X k_y,
\end{equation}
and the group velocity is given by $\bv_{(s_X,s_Y)} = \nabla_{\bk} \, E_{(s_X,s_Y)} \simeq (s_Y,\, -s_X).$
Note that each spin sector corresponds to a chiral channel with velocity $(s_Y, -s_X)$.
The constant energy contours (Fermi surfaces) of the dispersion relation are also open curves.
Importantly, these properties imply that the Hamiltonian~\eqref{eq:H0csr_full} is anomalous (and cannot be realized in a lattice model in 2D without being compensated by other low-energy degrees of freedom).
More concretely, the CSR model has a mixed 't Hooft anomaly involving charge conservation and spin conservation symmetries $U(1)_c \times U(1)_s$, where $c$ and $s$ stand for charge and spin, respectively~\cite{hwang2026spin}.

Despite this, we can attempt a simple lattice regularization of the CSR model~\eqref{eq:H0csr_full}:
\begin{equation}
H_{\rm lat}(\bk) = \sin k_x \, S_Y- \sin k_y \, S_X.
\label{eq:H_lat}
\end{equation}
However, as expected, the Nielsen-Ninomiya fermion doubling theorem leads to anomaly cancelation between the four lattice fermionic species near $(0,0), (\pi,0), (0,\pi),$ and $(\pi,\pi)$~\cite{nielsen1981no}.
Although in a Hermitian, lattice model setting, the mixed charge-spin anomaly is compensated, non-Hermiticity provides a loophole~\cite{LeeAhnZhouVishwanath2019, zhu2023higher}.
In fact, by adding an imaginary mass term to Eq.~\eqref{eq:H_lat} that does not discriminate between different spin sectors, but dampens all momentum patches in the BZ except, say a patch near $\Gamma=(0,0),$ we can realize the anomalous dynamics.

\begin{figure}[t]
\centering
\includegraphics[width=0.6 \linewidth]{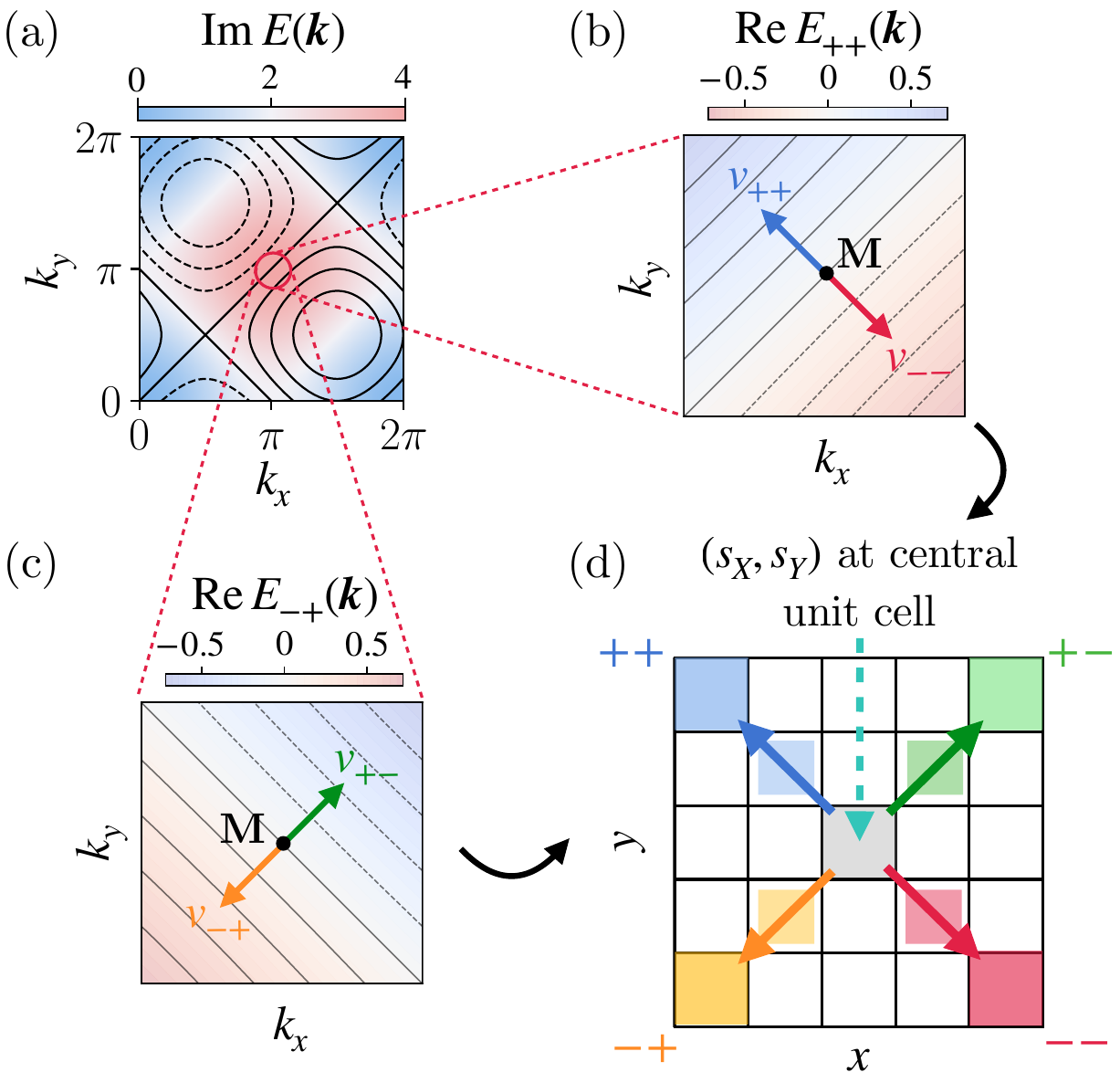}
\caption{\textbf{Sector-resolved non-Hermitian skin effect in the commuting-spin Rashba model.}
\textbf{(a)} The imaginary part of the spectrum, ${\rm Im} \, E(\bk)$, of the nH CSR Hamiltonian~\eqref{eq:Hcsr_nh_full} with $\gamma>0$ over the BZ. Because the imaginary part is maximal near the ${\rm M}=(\pi,\pi)$ point, the long-lived dynamics is governed by modes in its vicinity.
\textbf{(b,c)} Real-energy contours for representative sectors, shown here for $E_{++}(\bk)$ and $E_{-+}(\bk)$, together with the corresponding group velocities near ${\rm M}$.
The arrows indicate that different spin sectors carry distinct directional drifts, even though they are selected from the same long-lived region of momentum space.
\textbf{(d)} Real-space consequence of this sector-dependent drift under open boundary conditions.
A local excitation decomposes into the four simultaneous eigenmodes $(s_X,s_Y)=(\pm,\pm)$, which are funneled toward different corners of the sample.
The CSR structure converts internal spin labels into geometrically separated accumulation channels, realizing a sector-resolved reciprocal non-Hermitian skin effect.}
\label{fig:theory_figure}
\end{figure}

The non-Hermitian extension of the CSR model (hereafter referred to as the nH CSR model) we propose is thus:
\begin{equation}
H(\bk) = H_{\rm lat}(\bk)+ i\gamma \, m(\bk) \, \mathbb{I}_4,
\quad
m(\bk) = 2-\cos k_x-\cos k_y,
\label{eq:Hcsr_nh_full}
\end{equation} 
where $\gamma$ is the damping parameter.
The role of the imaginary mass term is to reshape the lifetime landscape in momentum space~\cite{LeeAhnZhouVishwanath2019, zhu2023higher}, while the internal structure remains entirely controlled by $H_{\rm lat}$. This interpretation becomes especially transparent near the ${\rm M}=(\pi,\pi)$ [$\Gamma = (0,0)$] point in the BZ, where $m(\bk)$ is maximal [minimal] and hence the modes are least damped for $\gamma>0$ [$\gamma<0$], as indicated by the imaginary part of the spectrum shown in Fig.~\ref{fig:theory_figure}(a).
Writing $\bk={\rm M}+\bq$, we have $\sin k_x\simeq -q_x$ and $\sin k_y \simeq -q_y$, and thus, the dispersion in a spin sector $(s_X, s_Y)$ is given by:
\begin{equation}
E_{(s_X,s_Y)} ({\rm M}+\bq) \simeq -s_Y q_x+s_X q_y + i\gamma \, m({\rm M}).
\end{equation}
The corresponding group velocity is given by: $\bv_{(s_X,s_Y)} = \nabla_{\bq} \, {\rm Re} \, E_{(s_X,s_Y)} \simeq (-s_Y,\; s_X).$
Thus, each spin sector carries a distinct directional current, as shown in Fig.~\ref{fig:theory_figure}(b,c).
Once open boundary conditions are imposed, this current converts directly into corner accumulation, as illustrated in Fig.~\ref{fig:theory_figure}(d).
The four simultaneous eigenvalues $(s_X,s_Y)$ are, therefore, mapped to four distinct corners of the sample.

In this sense, the nH CSR model under open boundary conditions acts as a \emph{spatial analyzer} or \emph{demultiplexer} of the conserved CSR sectors: the internal quantum numbers are transcribed into sharply separated position-space outputs.
This behavior is closely connected to the mixed charge--spin anomaly of the Hermitian CSR model, which links the charge and spin responses: an electromagnetic field drives an anomalous spin response, while a ``spin" gauge field produces the corresponding charge response~\cite{hwang2026spin}.

To make this connection precise, let $\mathbf{R}=(R_x,R_y)$ denote the position of a unit cell, and let $\rho(\mathbf{R})$ and $s_\mu(\mathbf{R})$, with $\mu=X,Y$, denote the local charge and spin densities, respectively.
We define the charge and spin dipole moments as
\begin{align}
P_i^{c} = \sum_{\mathbf{R}} R_i \, \delta \rho (\mathbf{R}),
\quad
P_i^{s_\mu} = \sum_{\mathbf{R}} R_i \, \delta s_\mu (\mathbf{R}),
\end{align}
for $i=x,y$, where $\delta \rho (\mathbf{R}) = \rho (\mathbf{R}) - \frac{Q}{N_{\rm uc}}$ and $\delta s_\mu (\mathbf{R}) = s_\mu (\mathbf{R}) - \frac{S_\mu}{N_{\rm uc}}$ with $Q \equiv \sum_{\mathbf{R}} \rho (\mathbf{R})$, $S_\mu \equiv \sum_{\mathbf{R}} s_\mu (\mathbf{R})$, and $N_{\rm uc}$ the number of unit cells in the system.
The subtraction of the uniform background makes these first moments independent of the choice of spatial origin~\cite{jacopo_multipole}.
The conventional NHSE arises from an anomalous bulk charge current that generates a maximal charge dipole $P^c_i$ under OBC~\cite{jacopo_multipole}.
Similarly, the nH CSR dynamics manifest the underlying mixed charge--spin anomaly in two complementary ways.
First, the analog of a charge-like excitation, i.e., an excitation built from a linear combination of excitations having definite spin, but where the net spin vanishes, results in a spin-resolved corner localization, and hence produces an extremal spin dipole moment $P^{s_\mu}_{i}$ under OBC.
Second, a charge-neutral excitation, but with a definite, non-vanishing spin, results in an ordinary skin effect and hence the production of a maximal charge dipole moment (see Fig.~\ref{fig:diffusion_expt_results}(c) for an example of the former, and Figs.~\ref{fig:diffusion_expt_results}(a),(b) for examples of the latter).

Although the CSR model presented in Eq.~\eqref{eq:H0csr_full} consists of two internal degrees of freedom, the general commuting spin structure and spin-dependent skin effects are not restricted to it.
In fact, we can push the spatial demultiplexing of internal degrees of freedom well beyond the CSR model, which was originally motivated in a quantum materials context~\cite{hwang2026spin}.
Since our work focuses on engineered materials we can generalize the CSR model to an arbitrary $N_s$ number of internal spin degrees of freedom, and we show supporting numerical simulations in Section~\ref{sec:maintext_gen_CSR}.
We will see below that such a generalization can be leveraged for more advanced applications.

\section{Topolectrical implementation and spin-selective transport}
To directly probe the spin-resolved non-Hermitian dynamics generated by Eq.~\eqref{eq:Hcsr_nh_full}, we implement the corresponding tight-binding model in a topolectrical circuit ~\cite{Lee2018TopolectricalCircuits}.
In a topolectrical circuit, a tight-binding Hamiltonian is encoded in the circuit Laplacian $J$, which is determined by the frequency-dependent admittances of passive circuit elements such as resistors, capacitors, and inductors.
Because the Laplacian of a passive circuit is symmetric, this construction requires the corresponding Hamiltonian to be reciprocal, i.e., $H(\bk)=H^{T}(-\bk)$.
It can be easily verified that the non-Hermitian CSR model is indeed reciprocal.

\begin{figure}
\centering
\includegraphics[width=0.9\linewidth]{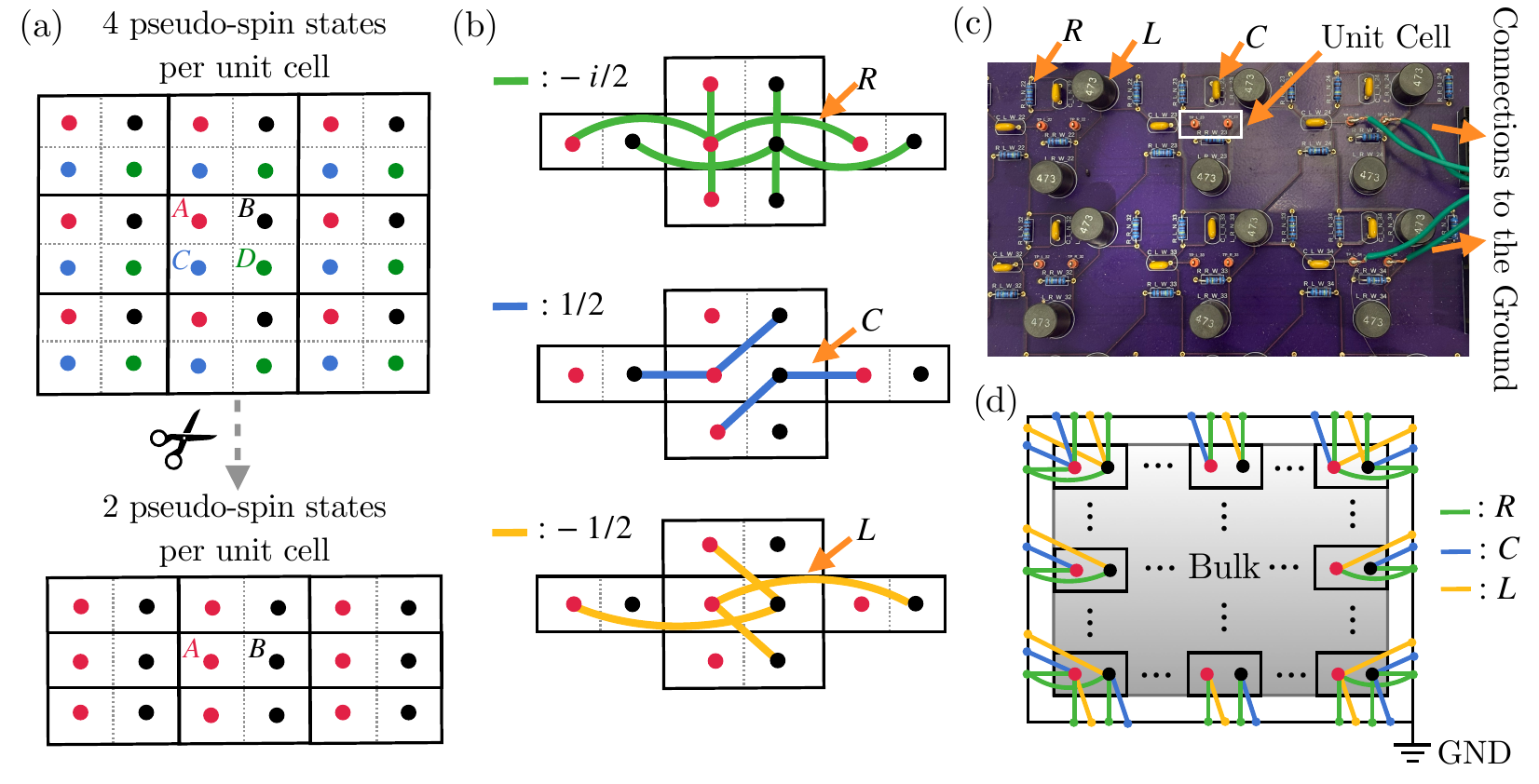}
\caption{\textbf{Topolectrical realization of the non-Hermitian commuting-spin Rashba model and its sector-selective dynamics.}
\textbf{(a)} Schematic reduction from the full four-state spin structure of the commuting-spin Rashba model to the two-state subspace used in the reciprocal circuit implementation.
We represent the internal spin degrees of freedom by sublattice nodes in the circuit.
The full CSR model contains four sublattice nodes (A, B, C, and D) per unit cell, while the reduced model contains only the top two sublattice nodes (A and B) per unit cell.
\textbf{(b)} Real-space mapping of the reduced Hamiltonian onto reciprocal nearest-neighbor couplings between adjacent unit cells.
The three coupling amplitudes are implemented using passive circuit elements, with the different colored bonds indicating the terms realized by resistors, capacitors, and inductors.
\textbf{(c)} Photograph of a representative portion of the circuit board, showing the two-node unit-cell structure and the corresponding passive-element network.
\textbf{(d)} Schematic of the full lattice implementation, including the bulk coupling pattern and the boundary connections to ground that generate the non-Hermitian skin dynamics.
}
\label{fig:circuit_and_simulations}
\end{figure}

For the purposes of demonstrating spin-selective skin transport, it is sufficient to restrict ourselves to the upper $2\times 2$ block of Eq.~\eqref{eq:Hcsr_nh_full}, corresponding to the $(s_X,s_Y)=(+,+)$ and $(-,-)$ sectors.
At the operating frequency, the experimental circuit realizes this reduced model with $\gamma=1$ [Fig.~\ref{fig:circuit_and_simulations}(a)].
Each unit cell of the reduced model contains a pair of nodes, which together represent an internal spin degree of freedom.
We label the sublattice nodes by $A$ and $B$.
This reduced model already captures the essential mixed-anomaly-driven demultiplexing mechanism, while remaining fully compatible with the reciprocity constraint required for a passive circuit implementation.

The real-space couplings corresponding to this reduced Hamiltonian are encoded through a network of resistors, capacitors, and inductors, as shown in Fig.~\ref{fig:circuit_and_simulations}(b), and a representative segment of the printed circuit board is shown in Fig.~\ref{fig:circuit_and_simulations}(c).
The diagonal part of the Hamiltonian is implemented through reciprocal couplings between sites belonging to the same sublattice in neighboring unit cells, while the off-diagonal structure is implemented through inductive and capacitive couplings between opposite sublattices.
The nodes lying at the boundary unit cells have unbalanced admittances that make the corresponding diagonal terms in the circuit Laplacian different from the bulk value.
To fix this, we connect the boundary nodes to ground via appropriate components to ensure uniformity of the diagonal terms throughout the circuit.
The connections to the ground line are illustrated in Fig.~\ref{fig:circuit_and_simulations}(d).
Further implementation details are provided in the Supplementary Material (SM)~\cite{supple}.

\begin{figure}
\centering
\includegraphics[width=0.9\linewidth]{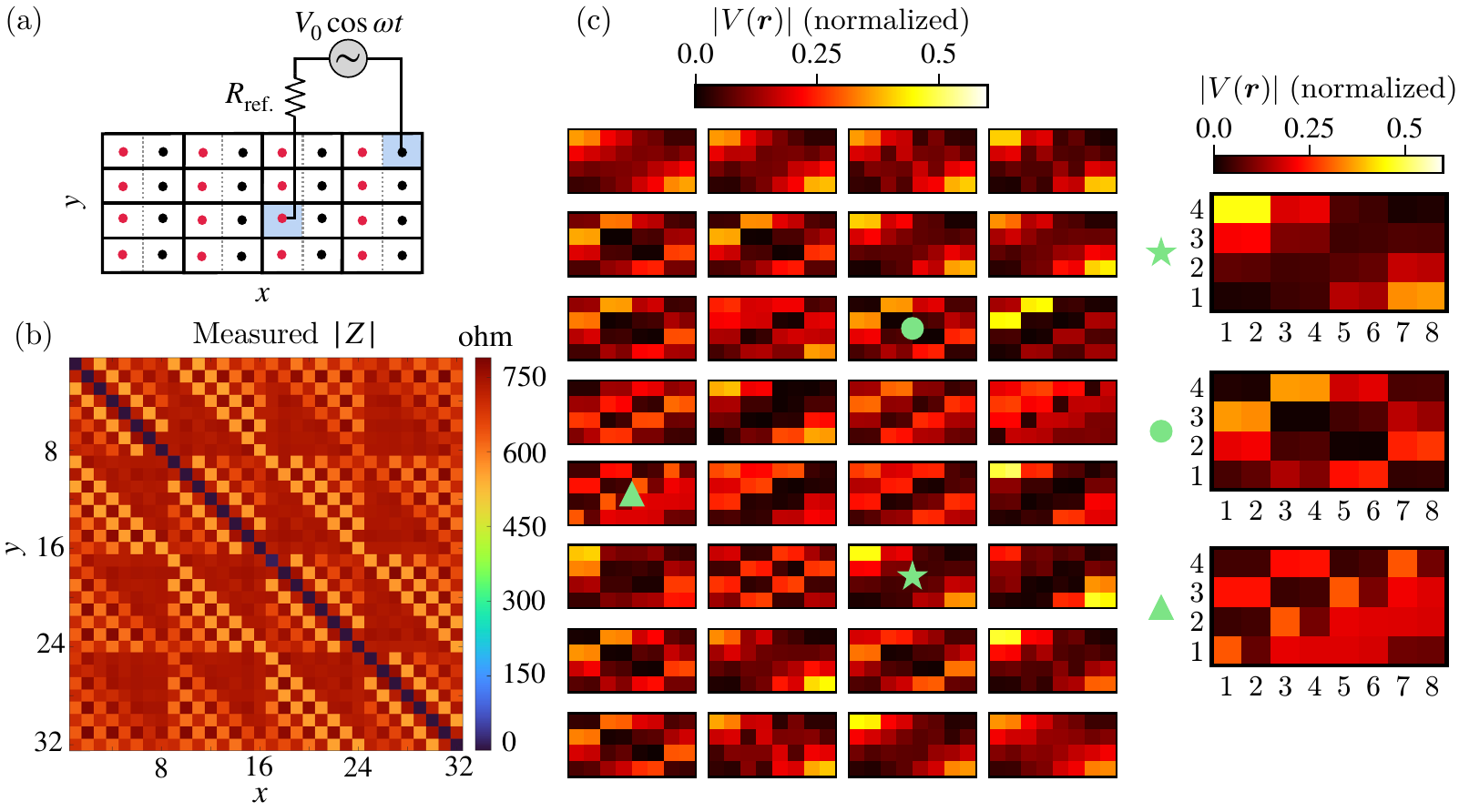}
\caption{\textbf{Eigenmodes of the circuit Laplacian reconstructed from two-point impedance measurements.}
\textbf{(a)} A sinusoidal voltage source $V_0\cos(\omega t)$ drives the circuit through a reference resistor $R_{\mathrm{ref}}$ to measure the impedance between node pairs.
\textbf{(b)} Measured two-point impedance magnitude $|Z_{ij}|$ between nodes $i$ and $j$ in the $32$-node circuit.
\textbf{(c)} Spatial profiles of all $32$ right eigenmodes of the circuit Laplacian, reconstructed from the symmetrized complex impedances and the nominal boundary shunt admittances of Fig.~2(d). Each map plots the normalized voltage amplitude $|V(\boldsymbol{r})|$, with the $A$ and $B$ nodes of each unit cell placed side by side. Enlarged panels highlight a corner-localized mode (star), an edge-localized mode (circle), and the most spatially extended mode (triangle). Of the $32$ modes, $19$ peak in the upper-left or lower-right corner cell.}
\label{fig:impedance_matrix_and_eigenstates}
\end{figure}

In the frequency domain, the topolectrical circuit mapping takes the form $J(\omega)\propto -iH,$ so that the eigenmodes of the effective Hamiltonian are directly realized as voltage eigenmodes of the circuit Laplacian.
A useful feature of our realization is that the spin eigenvectors differ only in the relative phase between sublattice components.
Within a unit cell, the unnormalized eigenmodes are $(1,\pm i)$, which correspond in the time domain to voltage drives of the form $(\cos\omega t,\mp \sin\omega t)$.
Thus, a given spin sector may be locally injected into the circuit by applying two phase-locked voltage signals with a relative phase difference of $\pm\pi/2$ on the two nodes of a chosen unit cell.
This provides a particularly straightforward route to testing the spin-selective non-Hermitian transport predicted by the theory.
 
We first verify that the circuit faithfully reproduces the target model by measuring the two-point impedance matrix, as illustrated in Fig.~\ref{fig:impedance_matrix_and_eigenstates}(a), and comparing it with the theoretical prediction obtained from the inverse of the Laplacian.
The measured impedance matrix, shown in Fig.~\ref{fig:impedance_matrix_and_eigenstates}(b), agrees well with theoretical calculation (see Fig.~2 of the SM~\cite{supple} for the comparison).
Furthermore, the eigenstates of the circuit Laplacian constructed from the measured impedance matrix, shown in Fig.~\ref{fig:impedance_matrix_and_eigenstates}(c), clearly highlight the abundance of corner localized states, as expected.
Having established this correspondence, we then use phase-controlled local drives to inject definite spin eigenmodes into different unit cells and measure the resulting steady-state voltage profile across the circuit.

\begin{figure}
\centering
\includegraphics[width=0.75\linewidth]{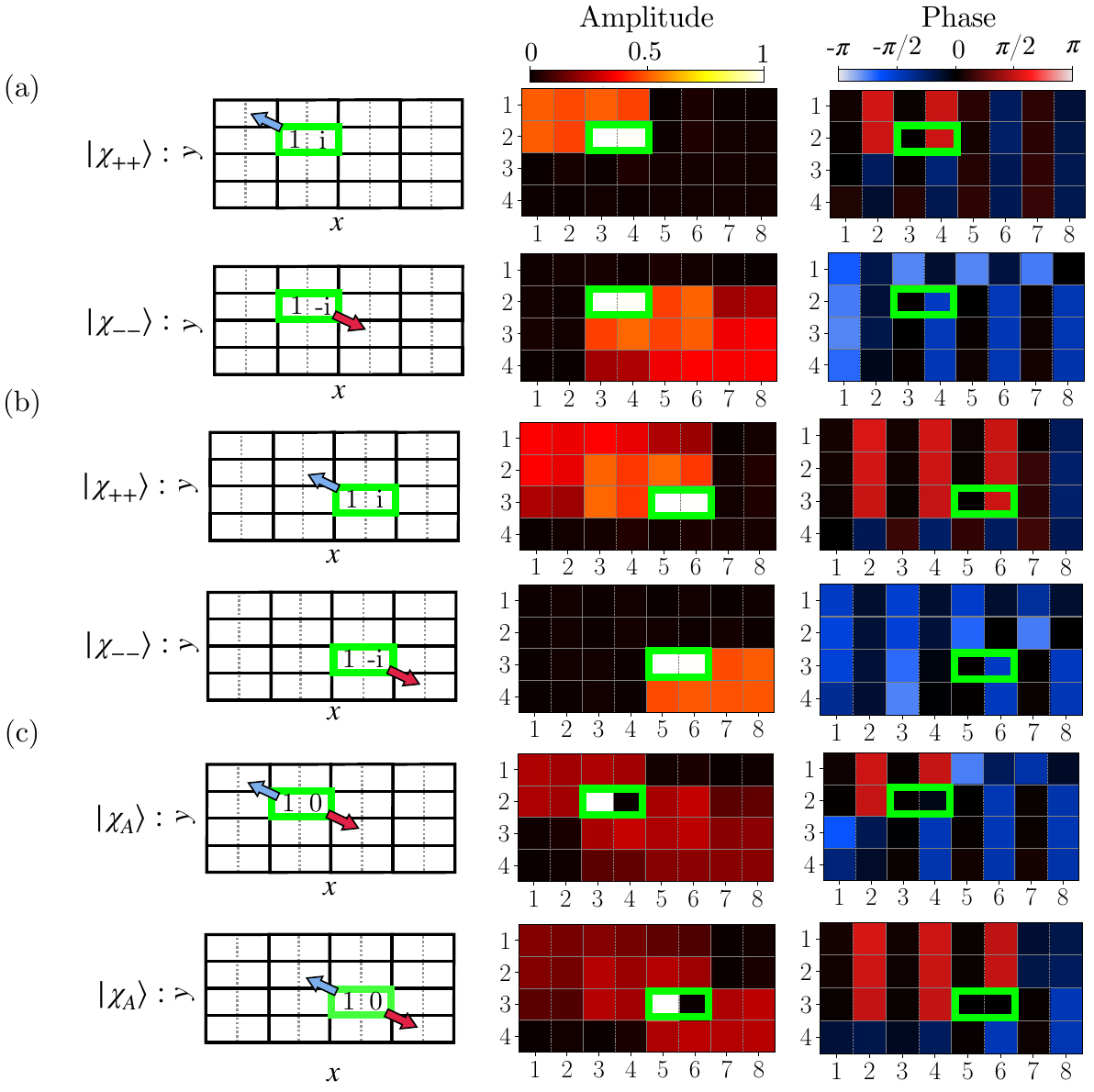}
\caption{\textbf{Experimental observation of spin-selective non-Hermitian transport.}
\textbf{(a,b)} Measured amplitude and relative phase response to local injection of the $(+,+)$ and $(-,-)$ spin eigenmodes on two different unit cells.
In each row, the leftmost panel shows the expected propagation direction schematically, with the green box indicating the excited unit cell.
The middle and right panels show the measured voltage magnitude and phase, respectively.
Independent of the injection position, the $(+,+)$ mode is funneled toward the top-left corner, while the $(-,-)$ mode is directed toward the bottom-right corner.
The phase profiles retain the characteristic $\pm \pi/2$ phase structure of the injected eigenmodes, confirming that the spin character is preserved during the propagation.
\textbf{(c)} Response to excitation of a single node within a unit cell, corresponding to a spin state $(1,0)$ that is a coherent superposition of the two spin eigenmodes.
In this case, the measured signal separates into two branches: the $(+,+)$ component propagates toward the top-left corner, while the $(-,-)$ component is funneled toward the bottom-right corner.
The figure, therefore, directly demonstrates reciprocal spin demultiplexing in real space, with non-Hermiticity converting internal spin content into corner-resolved output channels.}
\label{fig:diffusion_expt_results}
\end{figure}

Fig.~\ref{fig:diffusion_expt_results} summarizes the measured output voltage profiles of the circuit for a set of representative local excitations.
Panels~(a) and (b) show the magnitude and relative phase of the output voltages when the $(s_X,s_Y)=(+,+)$ and $(-,-)$ spin eigenmodes are injected into two different unit cells.
In both cases, the $(+,+)$ excitation is funneled toward the top-left corner, whereas the $(-,-)$ excitation is directed toward the bottom-right corner.
Just as importantly, the measured phase profiles retain the characteristic $\pm \pi/2$ relative phase between the two nodes within a unit cell, confirming that the spin character of the injected mode is preserved during propagation.
Panel~(c) shows the response to a local excitation on only one node of a unit cell, corresponding to the state $(1,0)$, which is a coherent superposition of the two spin eigenmodes.
In this case, the measured output clearly splits into two branches, with the $(+,+)$ component propagating toward the top-left corner and the $(-,-)$ component propagating toward the bottom-right corner.
Here, the local input with no definite spin can be thought of as a charge-like input.
From the underlying mixed anomaly, we expect that inputting charge would lead to the production of a spin dipole moment in the system.
Our measurements (Fig.~\ref{fig:diffusion_expt_results}(a,b)) also show that an input with a definite spin gives rise to an ordinary skin effect, which may be interpreted as the production of a charge dipole moment~\cite{jacopo_multipole}.
Thus, we can regard these experimental results as direct probes of the mixed $U(1)_c \times U(1)_s$ anomalous dynamics underlying the nH CSR model.
Moreover, these measurements provide direct evidence that the non-Hermitian dynamics do not indiscriminately localize states at the boundary, but spatially separate the internal spin content of an arbitrary local excitation into distinct corner-resolved output channels, thereby acting as a demultiplexer for the internal spin.

\section{Generalized commuting-spin Rashba Model and Applications}
\label{sec:maintext_gen_CSR}
In engineered materials, the commuting-spin construction can be extended beyond two internal spin degrees of freedom. More generally, we can introduce $N_s$ mutually commuting spin operators $S_a$, one for each channel, and associate each channel with a lattice vector $\bd_a$ that sets its spatial \emph{routing} direction. Each channel can be either empty or occupied. When channel $a$ is occupied, $S_a$ acts as $\sigma_y$ in the $(A_a,B_a)$ basis, and its two spin eigenstates have eigenvalues $s_a=\pm1$. When the channel is empty, the operator $S_a$ annihilates the empty state, so $s_a=0$. Its square, $n_a=S_a^2$, therefore measures the occupation of channel $a$, with eigenvalue $1$ for either occupied spin state and $0$ for the empty state. When all channels are occupied, we recover the usual $2^{N_s}$-dimensional spin space $(\mathbb{C}^2)^{\otimes N_s}$. For example, with two occupied channels, the spin operators are $S_1=\sigma_y\otimes\mathbb{I}_2$ and $S_2=\mathbb{I}_2\otimes\sigma_y$.

The generalized CSR Hamiltonian is then given by
\begin{equation}
    H(\bk)=\sum_{a=1}^{N_s}
    \left[
        -\lambda_a S_a\sin(\bd_a\cdot\bk)
        +i\gamma_a n_a\bigl(1-\cos(\bd_a\cdot\bk)\bigr)
    \right],
    \label{eq:gCSR_main}
\end{equation}
where we take $\lambda_a,\gamma_a>0$ for every $a$.
The first term assigns opposite velocities to the two spin states of an occupied channel. The second term acts equally on these two states and vanishes when the channel is empty. In particular, the sign convention in Eq.~\eqref{eq:gCSR_main} recovers Eq.~\eqref{eq:Hcsr_nh_full} in the fully occupied two-channel sector by taking $S_1=S_X$, $S_2=S_Y$, $\bd_1=\hat{\boldsymbol y}$, and $\bd_2=-\hat{\boldsymbol x}$, with $\lambda_1=\lambda_2=1$ and $\gamma_1=\gamma_2=\gamma$.

Since the $S_a$ commute, we can label a joint spin eigenstate by $\bs=(s_1,\ldots,s_{N_s})$. In this state, channel $a$ contributes $\gamma_a s_a^2[1-\cos(\bd_a\cdot\bk)]$ to the imaginary part of the energy. Under time evolution $e^{-iHt}$, the dominant bulk momenta are those that maximize this imaginary part. If $\bk_\ast$ satisfies $\bd_a\cdot\bk_\ast=\pi\bmod 2\pi$ for every occupied channel, then all of their contributions are maximal there. At this momentum, $\cos(\bd_a\cdot\bk_\ast)=-1$ for each occupied channel, and the group velocity is
\begin{equation}
    \bv_{\bs}(\bk_\ast)
    =\left.\nabla_{\bk}\mathrm{Re}\,E_{\bs}(\bk)\right|_{\bk_\ast}
    =\sum_{a=1}^{N_s}s_a\lambda_a\bd_a .
\end{equation}
Thus, the spin configuration determines the drift through the vector sum of the routing directions of the occupied channels, weighted by $s_a\lambda_a$. The Hamiltonian remains reciprocal, $H(\bk)=H^T(-\bk)$, since $S_a^T=-S_a$ and $n_a^T=n_a$ in the node basis, and hence a mapping to a passive circuit is possible.

\begin{figure}
\centering
\includegraphics[width=\linewidth]{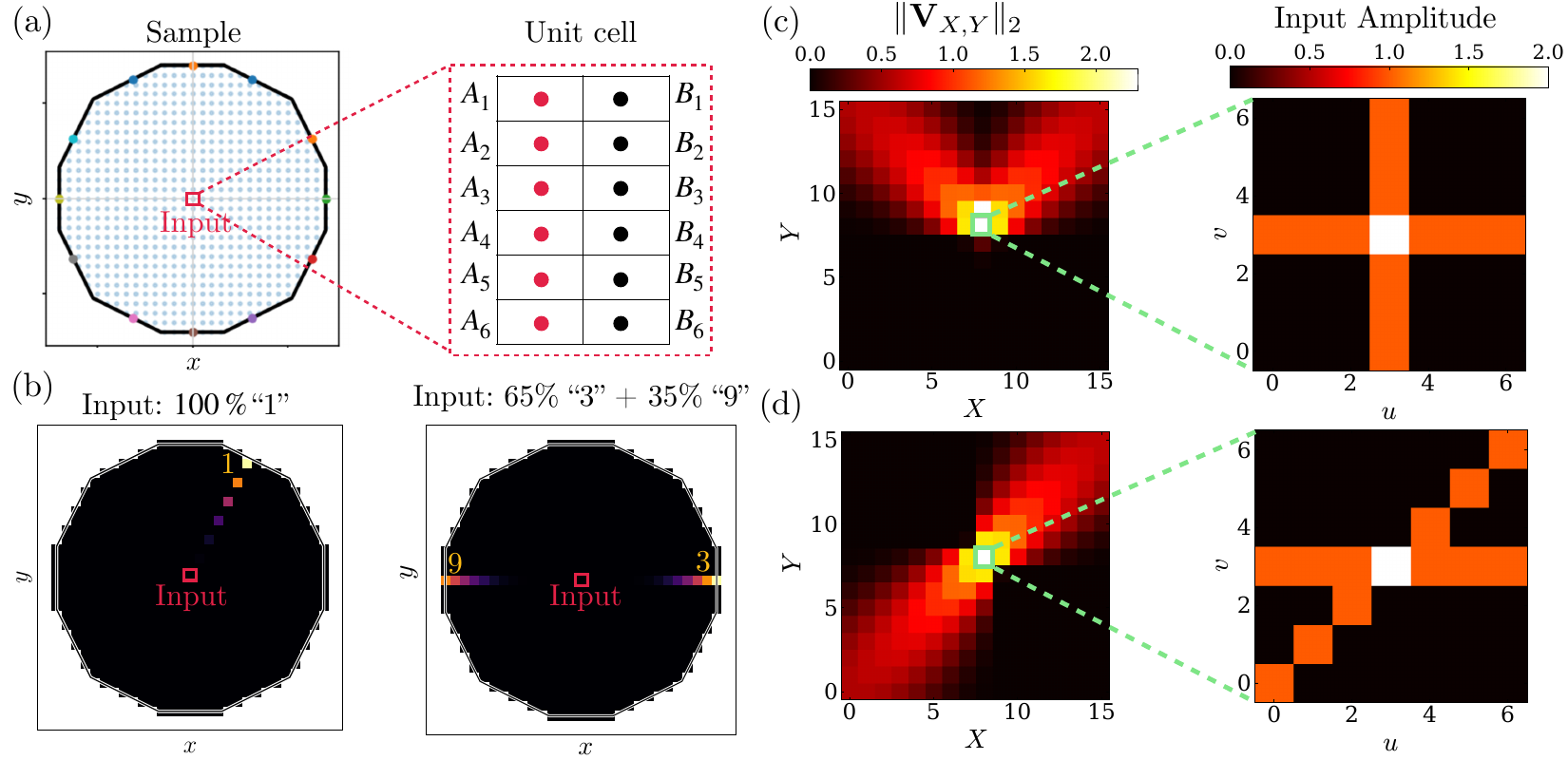}
\caption{\textbf{Spatial routing and pattern recognition in the generalized commuting-spin Rashba model.}
(a) Dodecagonal sample used for the clock demonstration (left) and the six pairs of nodes $(A_a,B_a)$ in each unit cell (right). The two spin eigenstates of each pair are routed toward opposite edges of the sample, giving twelve output positions labeled by the numerals of a clock.
(b) Final states obtained by evolving an excitation initially localized in the central unit cell (red) under the generalized non-Hermitian CSR Hamiltonian. A pure ``1'' input reaches the 1~o'clock edge (left), while a superposition with weights of $65\%$ in ``3'' and $35\%$ in ``9'' reaches the 3 and 9~o'clock edges (right). The center-to-edge distance is $R=14$ lattice spacings. We choose $\gamma_a=\gamma_0/|\bd_a|$ and $\lambda_a=0.985\,\gamma_a$ so that all six channels have the same propagation speed. The color intensity gives the magnitude of the final-state amplitude in each unit cell at $t_{\rm f}\simeq 19.2\,\hbar/\gamma_0$.
(c),(d) Pattern recognition in a $16\times16$ circuit, showing the $7\times7$ input image applied to the central unit cell (right) alongside the resulting steady-state voltage response (left). Each input line is one pixel wide with unit amplitude, yielding an amplitude of $2$ at their intersection. In (c), the horizontal and vertical lines direct signals toward the upper-right and upper-left corners, respectively. Replacing the vertical line with a positive-slope diagonal in (d) shifts the corresponding signal to the lower-left corner, while the horizontal-line response remains in the upper right. The color scale shows the Euclidean norm of the node voltages in cell $(X,Y)$, $\|\mathbf{V}_{X,Y}\|_2$, in units of the single-line source amplitude. Simulations retain $n_\ast=3$ positive Fourier harmonics per orientation with $t_x=t_y=\gamma_x=\gamma_y=1$, $\gamma_0=2.015$, and $\eta_\perp=3$, and drive the central cell with $A$ and $B$ source voltages in quadrature ($V_B^{\rm src}=iV_A^{\rm src}$).
}
\label{fig:gCSR}
\end{figure}

We illustrate this routing principle using the ``clock'' geometry shown in Fig.~\ref{fig:gCSR}(a,b). For this demonstration, we take six channels and work in the single-excitation sector, where $\sum_a n_a=1$. Each unit cell then has twelve basis states $\ket{a,s}$, labeled by the occupied pair $a$ and its spin $s=\pm1$. In this sector, $S_a=\ket{a}\bra{a}\otimes\sigma_y$ and $n_a=\ket{a}\bra{a}\otimes\mathbb{I}_2$, so only the routing vector of the occupied pair enters its dispersion. In channel $a$, the imaginary part of the energy is largest whenever $\bd_a\cdot\bk=\pi\pmod{2\pi}$, regardless of the momentum component perpendicular to $\bd_a$. For our choice of routing vectors, $d_{a,x}+d_{a,y}$ is odd for every $a$, so ${\rm M}=(\pi,\pi)$ satisfies this condition in all six channels. At any momentum satisfying this condition, the group velocity is $\bv_{a,s}=s\lambda_a\bd_a$. The two spin states thus travel toward opposite ends of the same clock diameter, with $\ket{a,+}$ moving toward position $a$ and $\ket{a,-}$ toward position $a+6$.

The linearity of the dynamics allows several spin components to be routed simultaneously. For example, pair $a=3$ has $\bd_3=(1,0)$. In the ordered basis $(A_3,B_3)$, the spinors $(1,i)^T/\sqrt{2}$ and $(1,-i)^T/\sqrt{2}$ therefore propagate toward the 3 and 9~o'clock edges, respectively. A central excitation prepared in a superposition of these states with initial weights of $65\%$ and $35\%$ produces accumulation at both edges [Fig.~\ref{fig:gCSR}(b), right]. The two components retain their relative weights because their spatial profiles are related by inversion about the driven cell. The passive circuit realizing $J(\omega_0)=-iY_\ast H$ with $Y_\ast>0$, together with the parameters used in this demonstration, is described in the SM~\cite{supple}.

We can push this idea a step further and use the generalized CSR architecture for pattern recognition. The idea is to write an input image into the central unit cell and use the spin-dependent routing to separate different features of the image. We can then identify which features are present by looking at the voltage response near the corners of the sample.

To be concrete, consider a circuit designed to distinguish four simple patterns: a horizontal line ($H$), a vertical line ($V$), and the two diagonals ($D_+$ and $D_-$). Each unit cell contains an $M\times M$ array of image pixels labeled by $(u,v)$ with $u,v\in\{0,\ldots,M-1\}$, and each pixel comprises two sublattice nodes, $A$ and $B$. With $u$ increasing to the right and $v$ upward, $D_+$ denotes the rising diagonal (constant $u-v$) and $D_-$ the falling diagonal (constant $u+v$).

We associate each orientation with a subspace of the pixel degrees of freedom, with corresponding projectors $\Pi_H$, $\Pi_V$, $\Pi_{D_+}$, and $\Pi_{D_-}$. To assign a spin to each feature, we define
\begin{equation}
\begin{split}
    M_X &= \Pi_H+\Pi_V-\Pi_{D_+}-\Pi_{D_-},\\
    M_Y &= -\Pi_H+\Pi_V+\Pi_{D_+}-\Pi_{D_-},
\end{split}
\end{equation}
and set $S_X=M_X\otimes\sigma_y$ and $S_Y=M_Y\otimes\sigma_y$, where $\sigma_y$ acts on the two sublattices. Because the four feature subspaces are mutually orthogonal, $S_X$ and $S_Y$ commute and square to the identity on the combined feature space.

In general, an input image also carries weight outside this feature space. For example, in a horizontal-line image, the voltage varies only from row to row; $\Pi_H$ captures all of these variations, leaving behind a uniform component equal to the average pixel voltage. Because the same holds for the other three templates, any superposition of lines includes a uniform background that carries no orientation information. To suppress the response to this background, we add an onsite term acting on the orthogonal complement of the feature space. Denoting the projector onto this complement by $P_\perp=(\mathbb{I}_{M^2}-\Pi_H-\Pi_V-\Pi_{D_+}-\Pi_{D_-})\otimes\mathbb{I}_2$, we take the pattern-recognition Hamiltonian to be
\begin{equation}
\begin{split}
    H(\bk) ={}& t_x\sin k_x\,S_Y-t_y\sin k_y\,S_X+i\bigl(\gamma_0-\gamma_x\cos k_x-\gamma_y\cos k_y\bigr)
    \mathbb{I}_{2M^2}+i\eta_\perp P_\perp .
\end{split}
\label{eq:H_pattern_recognition}
\end{equation}
Here, the spin-dependent terms retain the form of Eq.~\eqref{eq:Hcsr_nh_full}. In the circuit Laplacian $J=-iY_\ast H$, the final term contributes a positive admittance $Y_\ast\eta_\perp$ to the uniform background, while each of the four projected features is routed according to its spin eigenvalues. We take $t_x=t_y=\gamma_x=\gamma_y=1$, $\gamma_0 = 2.015$, and $\eta_{\perp} = 3$ for our simulations (more details in the SM~\cite{supple}). 

To operate the circuit, we apply the input image directly as a voltage profile on the central unit cell, with the two sublattices driven in quadrature, $V_B(u,v)=iV_A(u,v)$. This fixes the sublattice spinor to the $+1$ eigenstate of $\sigma_y$, so the signs in $M_X$ and $M_Y$ determine which feature goes to which corner. Consider, for example, a horizontal line. The component selected by $\Pi_H$ has spin eigenvalues $(s_X,s_Y)=(+1,-1)$. For $\gamma>0$, the imaginary part of the bulk dispersion is maximal at the ${\rm M}$ point, where the group velocity is $\boldsymbol{v}_{\boldsymbol{s}}=(-s_Y,s_X)$. The horizontal component thus moves toward the upper right, in agreement with the steady-state voltage response. In the same way, a vertical line gives a response toward the upper left, while the rising and falling diagonals give responses toward the lower left and lower right, respectively.

When the input contains multiple features, linearity allows them to be read out simultaneously. For example, the $H+V$ input in Fig.~\ref{fig:gCSR}(c) produces voltage signals directed toward the two upper corners. Replacing the vertical line with a rising diagonal preserves the horizontal signal in the upper right while generating a second signal toward the lower left [Fig.~\ref{fig:gCSR}(d)]. Details of the circuit construction and simulations are provided in Sec.~S5 of the SM~\cite{supple}.

\section{Discussion}
To summarize, we have identified a route to leverage anomalous dynamics to demultiplex internal degrees of freedom without non-reciprocal couplings.
The key ingredient is a commuting internal structure that decomposes the dynamics into independent eigen-sectors while preserving reciprocity of the full system.
Within each sector, non-Hermiticity generates directional amplification and, hence, spin-dependent drift, even though the complete Hamiltonian remains reciprocal when all sectors are taken together.
In finite geometries, this produces a spin-resolved non-Hermitian skin effect: different spin components are driven toward different physical boundaries of the system and, in two dimensions, can be funneled to distinct edges or corners.
The resulting accumulation is, therefore, a direct manifestation of the interplay between internal symmetry, lattice geometry, and boundary conditions.

Beyond the two-sector realization demonstrated experimentally, we generalize the CSR construction to an arbitrary number of mutually commuting internal degrees of freedom.
By associating each commuting sector with an independently chosen spatial direction, the generalized model maps a higher-dimensional internal state onto a set of spatially separated boundary outputs.
We illustrate this principle numerically using a multi-channel ``clock'' geometry, where different internal sectors are routed to distinct boundary locations corresponding to clock numerals.
We also demonstrate numerically that superpositions are separated into their constituent channels.
This enlarged routing space also enables information-processing tasks: as a concrete example, we use the generalized CSR architecture to perform pattern recognition by encoding different patterns in the internal state and resolving them through their spatial output~\cite{supple}.
 
More broadly, this construction provides a general design principle for spatially resolving internal information in reciprocal non-Hermitian systems.
Any platform supporting mutually commuting internal degrees of freedom---including photonic, mechanical, electrical, and other synthetic settings---can, in principle, realize analogous sector-resolved skin effects.
This mechanism connects mixed-anomaly physics with a practical framework for selective routing, demultiplexing, and information processing in reciprocal systems.

\section*{Methods}
We implemented Eq.~\eqref{eq:Hcsr_nh_full} in a topolectrical circuit built entirely from passive resistive, capacitive, and inductive elements.
The device consists of a $4\times 4$ array of unit cells, with each unit cell realizing the reduced $2\times 2$ block corresponding to the $(s_X,s_Y)=(+,+)$ and $(-,-)$ sectors.
In this representation, the two nodes within each unit cell encode the internal spin degree of freedom.
Since the spin eigenvectors take the form $(1,\pm i)$, the corresponding drive states can be selected directly in the experiment by applying two voltage signals with a controlled relative phase difference of $\pm \pi/2$ to the two nodes of a chosen unit cell.
In this way, the injected phase pattern determines which spin eigenmode is excited, providing a direct route to observing the channel-selective non-Hermitian transport discussed above.

The circuit was realized on a custom printed circuit board designed to encode the nearest-neighbor hopping pattern of the reduced non-Hermitian CSR model.
The central network was assembled using through-hole components with values $R=1470\,\Omega$ ($\pm 1\%$), $C=22\,\mathrm{nF}$ ($\pm 1\%$), and $L=47\,\mathrm{mH}$ ($\pm 5\%$).
All components were soldered directly onto the board to ensure mechanical stability and reproducible electrical connectivity.
The inter-node couplings that define the bulk lattice were incorporated into the PCB layout itself, while the couplings to ground required for the non-Hermitian implementation were added externally.
These ground connections were constructed on breadboards and then wired directly to the corresponding boundary nodes on the PCB.
This hybrid design allowed us to preserve a compact and robust bulk geometry while retaining the flexibility to implement the required boundary dissipation. The driving frequency was set to be $4.94\mathrm{~kHz}$ in all experiments.

To characterize the device, we first measured the full complex impedance matrix.
A sinusoidal voltage source was applied in series with a $1470\,\Omega$ reference resistor and the circuit under test.
By recording the voltage drop across the reference resistor, we determined the injected current using Kirchhoff's laws, and from this, we extracted the complex two-point impedance between all node pairs.
This procedure yields the experimental impedance matrix, which can be directly compared with the theoretical response of the circuit Laplacian (see the SM~\cite{supple}).

To probe the driven response and directly visualize the spin-selective transport, we used two synchronized voltage-output channels to excite the two nodes of a selected unit cell.
The relative phase difference between the two channels was chosen to match the desired spin eigenmode, thereby allowing us to launch either the $(+,+)$ or the $(-,-)$ sector locally.
The resulting voltage amplitudes and phases across the full circuit were then measured using multichannel data-acquisition hardware.
Signal generation was performed with a National Instruments cDAQ-9174 chassis equipped with an NI-9264 output module, while the voltage readout was obtained using Keysight U2331A acquisition hardware.
All measurements were automated and synchronized using MATLAB and its built-in data acquisition toolbox.
This setup allowed us to measure both the global impedance structure of the circuit and the real-space evolution of selected spin excitations within a single experimental platform.

\section*{Acknowledgments}
The authors would like to thank Dr. Gengming Liu for helpful discussions on the circuit development and measurements. This work was supported by the U.S. Office of Naval Research Multidisciplinary University Research Initiative (MURI) under Grant No. N00014-20-1-2325.
Y.H. received additional support from the Air Force Office of Scientific Research under award number FA9550-21-1-0131 and a UKRI Future Leaders Fellowship MR/Y017331/1.

\bibliography{refs.bib}

\end{document}


\title{Supplemental Information for ``Spin--position locking in a reciprocal non-Hermitian system"}

\author{Shashwat Chakraborty}
\affiliation{Department of Physics and Anthony J. Leggett Institute for Condensed Matter Theory, University of Illinois Urbana-Champaign, Urbana, Illinois 61801, USA}

\author{Samuel Panjwani}
\affiliation{Department of Mechanical Science and Engineering, University of Illinois Urbana-Champaign, Urbana, Illinois 61801, USA}

\author{Yoonseok Hwang}
\affiliation{Department of Physics and Anthony J. Leggett Institute for Condensed Matter Theory, University of Illinois Urbana-Champaign, Urbana, Illinois 61801, USA}
\affiliation{Blackett Laboratory, Imperial College London, London SW7 2AZ, United Kingdom}

\author{Gaurav Bahl*}
\affiliation{Department of Mechanical Science and Engineering, University of Illinois Urbana-Champaign, Urbana, Illinois 61801, USA}

\author{Taylor L. Hughes*}
\affiliation{Department of Physics and Anthony J. Leggett Institute for Condensed Matter Theory, University of Illinois Urbana-Champaign, Urbana, Illinois 61801, USA}

\maketitle

\section{Review of Topological Circuit Theory}
\label{sec:topocircuit}
In this section, we present a brief theoretical overview of topolectrical circuits \cite{Lee2018TopolectricalCircuits, zhu2023higher}. The current-voltage relation for any circuit consisting of only passive elements, such as resistors, capacitors, and inductors, can be completely characterized by Ohm's and Kirchhoff's laws. Consider a circuit consisting of nodes labeled by $a \,(= 1,2,\cdots, N)$ and passive elements connecting the nodes. The total current $I_a$ \textit{entering} a node $a$ is can be written using Kirchhoff's first law as follows:
\begin{equation}
\label{eq:kirch_first_law}
    I_a = \sum_{b\sim a} I_{a\to b} + I_{a\to G},
\end{equation}
where $I_{a\to b}$ denotes the current flowing from node $a$ to node $b$, and $I_{a\to G}$ is the current from $a$ to the ground. The notation $b\sim a$ is introduced to emphasize that we are only summing over nodes $b$ that are directly connected to $a$. The right-hand side of Eq.~\eqref{eq:kirch_first_law} is the total current \textit{leaving} the node $a$. We can express $I_{a\to b}$ in terms of the potential difference between nodes $a$ and $b$ as follows:
\begin{equation}
\label{eq:time_domain_IV_relation}
    \frac{dI_{a\to b}}{dt} = C_{ab} \frac{d^2(V_{a} - V_b)}{dt^2} + \frac{1}{R_{ab}} \frac{d(V_{a} - V_b)}{dt} + \frac{1}{L_{ab}}(V_a - V_b),
\end{equation}
where $V_i$ denotes the voltage at node $i$, and $C_{ab}, R_{ab},$ and $L_{ab}$ are the values of the capacitor, resistor, and inductor connecting nodes $a$ and $b$. For an AC voltage input of angular frequency $\omega$, Eq.~\eqref{eq:time_domain_IV_relation} simplifies to:
\begin{equation}
\begin{split}
    I_{a\to b}(\omega) &= i\omega C_{ab} (V_{a}(\omega) - V_{b}(\omega)) + \frac{1}{R_{ab}} (V_{a}(\omega) - V_b(\omega)) + \frac{1}{i\omega L_{ab}} (V_a(\omega) - V_b(\omega))\\
    &= \left[i\omega C_{ab} + \frac{1}{R_{ab}} + \frac{1}{i\omega L_{ab}}\right] (V_a(\omega) - V_b(\omega)). 
\end{split}
\end{equation}
Plugging this back into Eq.~\eqref{eq:time_domain_IV_relation} (in the frequency domain) gives the following relation:
\begin{equation}
\begin{split}
    I_{a}(\omega) &= \sum_{b\sim a}  \left[i\omega C_{ab} + \frac{1}{R_{ab}} + \frac{1}{i \omega L_{ab}}\right](V_a(\omega) - V_b(\omega)) + \left(i\omega C_{aG} + \frac{1}{R_{aG}} + \frac{1}{i\omega L_{aG}}\right) V_a(\omega)\\
    &= \sum_{b =1}^{N}J_{ab}(\omega) V_{b}(\omega),
\end{split}
\end{equation}
where $J_{ab}(\omega)$ is the circuit Laplacian matrix defined as:
\begin{equation}
    \begin{split}
        J_{ab}(\omega) &= -\left(i\omega C_{ab} + \frac{1}{R_{ab}} + \frac{1}{i \omega L_{ab}}\right) \quad (\text{for }b \sim a),\\
        J_{aa}(\omega) &=  \left(i\omega C_{aG} + \frac{1}{R_{aG}} + \frac{1}{i\omega L_{aG}}\right) + \sum_{b \sim a} \left(i\omega C_{ab} + \frac{1}{R_{ab}} + \frac{1}{i\omega L_{ab}}\right).
    \end{split}
\end{equation}
Note that $J_{ab}(\omega) = J_{ba}(\omega)$, i.e., $J_{ab}(\omega)$ is symmetric by definition. If the circuit contains only capacitors and inductors, the circuit Laplacian is anti-Hermitian, implying that $iJ(\omega)$ is Hermitian. However, generically, if the circuit contains all three passive components, then $iJ$ will be non-Hermitian (but symmetric). This is the key property of circuit Laplacians of passive circuits that was leveraged to develop the framework for topolectrical circuits. 

\begin{figure}
    \centering
    \includegraphics[width=0.9\linewidth]{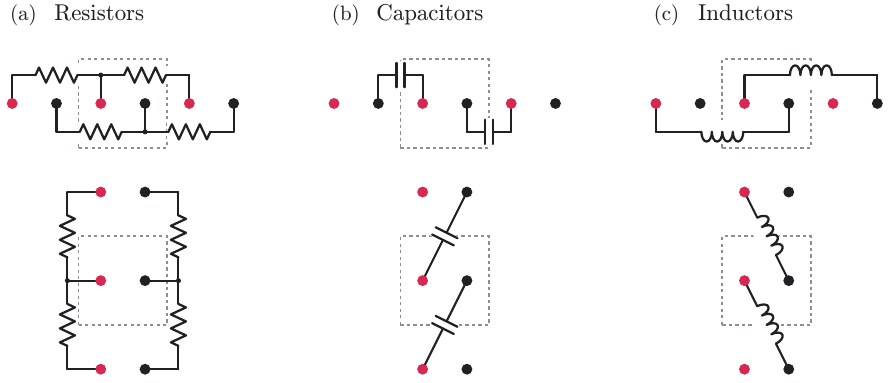} 
    \caption{Circuit connections between nodes in adjacent unit cells implementing the two-sublattice non-Hermitian CSR model. The red circles are sublattice $A$ sites, while the black circles represent sublattice $B$ sites. Panels (a), (b), and (c) show the resistive, capacitive, and inductive couplings, respectively, used to realize the required inter-unit-cell hopping amplitudes.}
    \label{fig:circuit_diagram}
\end{figure}
Consider a \textit{symmetric} tight-binding Hamiltonian $H$ (not necessarily Hermitian) in real space. Equivalently, one can consider a momentum space Hamiltonian $H(k)$ with \textit{reciprocity}, i.e., $H(\bm k) = H^T(-\bm k)$. Given such a Hamiltonian, owing to the fact that circuit Laplacians for passive circuits are symmetric, we can, in principle, build a circuit whose circuit Laplacian maps to $-iH$. The identifications made by this mapping are:
\begin{itemize}
    \item[(a)] the lattice sites of the Hamiltonian $\leftrightarrow$ nodes of the circuit,
    \item[(b)] the hopping amplitudes, $t_{ab}$, between two sites $a$ and $b$ in the Hamiltonian $\leftrightarrow$ $i$ times the net admittance between the corresponding nodes, $iJ_{ab}$, in the circuit,
    \item[(c)] the onsite potential profile of the Hamiltonian $\leftrightarrow$ the diagonal elements of the circuit Laplacian, $iJ_{aa}$. 
\end{itemize}

In this work, we considered the non-Hermitian commuting-spin Rashba Hamiltonian given by:
\begin{equation}
\label{eq:NH_CSR}
    H(\bk) = \sin k_x S_Y - \sin k_y S_X + i \gamma(m - \cos k_x - \cos k_y) \mathbb{I}_{4} \qquad (m = 2),
\end{equation}
where $S_X$ and $S_X$ are $4\times 4$ spin operators satisfying $[S_x, S_y] = 0$, and $\mathbb{I}_4$ is the $4\times 4$ identity matrix. A possible choice of the spin matrices is $S_X \equiv \tau^0 \otimes \sigma^y$ and $S_Y \equiv \tau^z \otimes \sigma^y$. For the purposes of demonstrating spin-filtering and corner localization, it suffices to reduce the $4\times 4$ model to one of its $2\times 2$ sectors. 

We represent the two internal spin degrees of freedom per unit cell by two sublattice nodes in each unit cell of the circuit. Here, we present the construction of the circuit whose Bloch circuit Laplacian is
\begin{equation}
J(\boldsymbol{k})=-2ih(\boldsymbol{k})Y_R,
\quad
h(\boldsymbol{k})=\sigma_y(\sin k_x-\sin k_y)+i(2-\cos k_x-\cos k_y)\mathbb{I}_2.
\label{eq:J_target_def}
\end{equation}
Note that we have set $\gamma = 1$ in the above, i.e., the above circuit Laplacian sits at an exceptional point of the model. Each unit cell $\br=(m,n)$ contains two nodes, denoted $A_{\boldsymbol{r}}$ and $B_{\boldsymbol{r}}$, corresponding to the two orbital (or sublattice) degrees of freedom.

We denote the resistive, capacitive, and inductive admittances by $Y_R=\frac{1}{R}$, $Y_C=i\omega C$, and $Y_L=\frac{1}{i\omega L}$, respectively. Writing the node voltages as
\begin{equation}
V_{\alpha,\boldsymbol{r}}=e^{i\boldsymbol{k}\cdot \boldsymbol{r}}v_\alpha(\boldsymbol{k}),
\quad \alpha=A,B,
\label{eq:bloch_voltage}
\end{equation}
the circuit equation takes the following form:
\begin{equation}
\bm I(\boldsymbol{k})=J(\boldsymbol{k})\bm V(\boldsymbol{k}),
\qquad
\bm V(\boldsymbol{k})=
\begin{pmatrix}
v_A(\boldsymbol{k})\\[2pt]
v_B(\boldsymbol{k})
\end{pmatrix}.
\label{eq:bloch_circuit_eq}
\end{equation}

\begin{figure}
    \centering
    \includegraphics[width=0.7\linewidth]{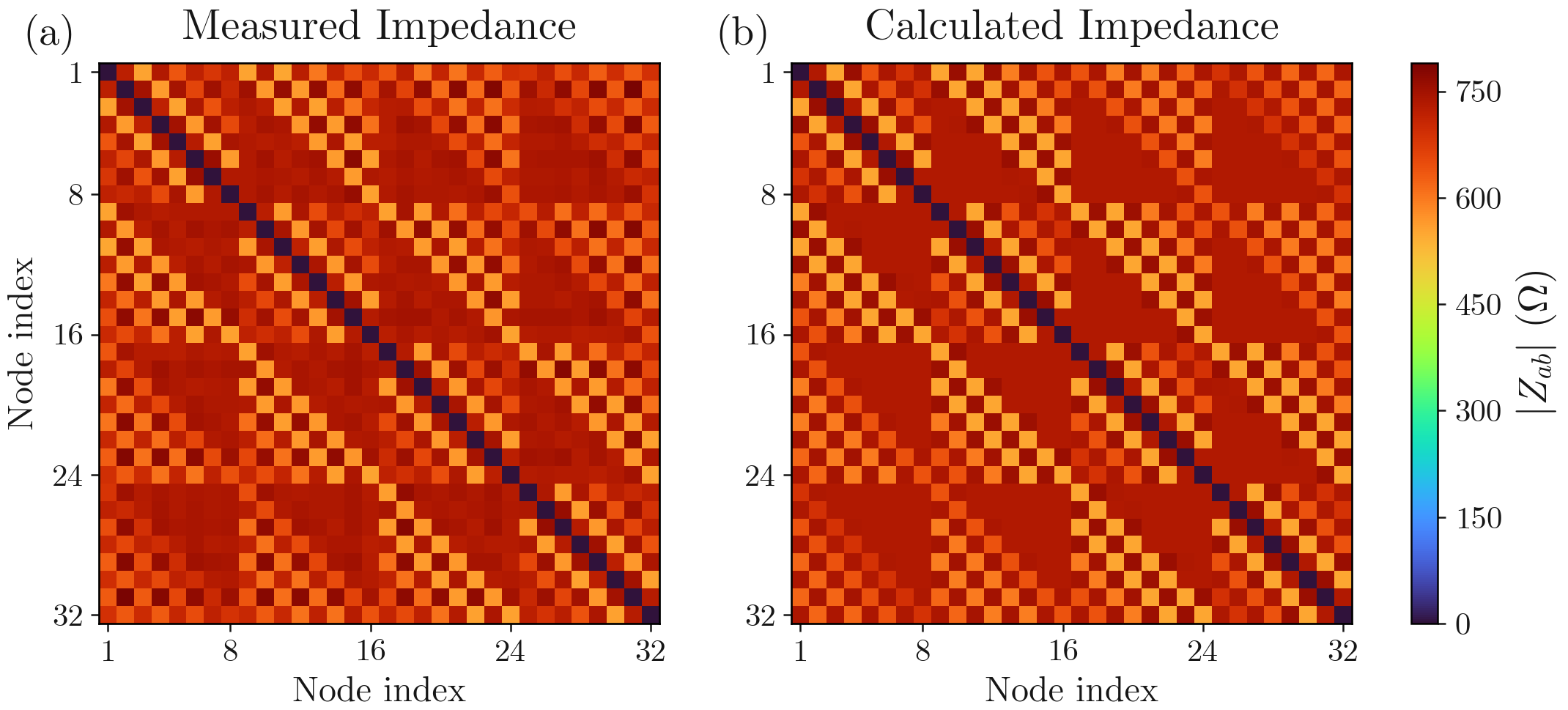}
    \caption{Comparison of the (a) experimentally and (b) theoretically obtained two-point impedance matrix.}
    \label{fig:theo_vs_exp_impedance}
\end{figure}

The target circuit Laplacian can be expressed in a $2\times 2$ matrix form as follows:
\begin{align}
J(\boldsymbol{k}) = 2Y_R(-i\,h(\boldsymbol{k}))
&=
2Y_R\left[-i\,\sigma_y(\sin k_x-\sin k_y)
+
(2-\cos k_x-\cos k_y)\mathbb{I}_2\right ]
\nonumber\\[3pt]
&= 2Y_R
\begin{pmatrix}
2-\cos k_x-\cos k_y & -\sin k_x+\sin k_y\\
\sin k_x-\sin k_y & 2-\cos k_x-\cos k_y
\end{pmatrix}.
\label{eq:J_target_matrix}
\end{align}

A bond of admittance $Y$ connecting the same sublattice in neighboring unit cells,
\begin{equation}
p_{\boldsymbol{r}}\longleftrightarrow p_{\boldsymbol{r}+\bm\delta},
\quad p\in\{A,B\},
\end{equation}
contributes the following to the diagonal of the Bloch circuit Laplacian:
\begin{equation}
J^{(\bm\delta)}_{pp}(\boldsymbol{k})
=
Y\bigl(2-e^{i\boldsymbol{k}\cdot\bm\delta}-e^{-i\boldsymbol{k}\cdot\bm\delta}\bigr)
=
2Y\bigl[1-\cos(\boldsymbol{k}\cdot\bm\delta)\bigr].
\label{eq:same_orbital_bond}
\end{equation}

A bond connecting different sublattices in neighboring unit cells, $A_{\boldsymbol{r}}\longleftrightarrow B_{\boldsymbol{r}+\bm\delta}$, contributes the following tto the off-diagonal matrix elements:
\begin{equation}
J_{AB}^{(\bm\delta)}(\boldsymbol{k})=-Y\,e^{i\boldsymbol{k}\cdot\bm\delta},
\quad
J_{BA}^{(\bm\delta)}(\boldsymbol{k})=-Y\,e^{-i\boldsymbol{k}\cdot\bm\delta},
\label{eq:cross_orbital_bond}
\end{equation}
together with a self-admittance $+Y$ on the two endpoints. Below, we will arrange capacitive and inductive cross-bonds so that these self-admittances cancel identically.

To generate the diagonal structure
\begin{equation}
2Y_R(2-\cos k_x-\cos k_y)\mathbb{I}_2,
\end{equation}
we connect like orbitals in neighboring unit cells via resistors.

Using Eq.~\eqref{eq:same_orbital_bond}, the total diagonal contribution is
\begin{align}
J_{\mathrm{diag}}(\boldsymbol{k})
&=
2Y_R(1-\cos k_x)\mathbb{I}_2
+
2Y_R(1-\cos k_y)\mathbb{I}_2
\nonumber\\
&=
2Y_R(2-\cos k_x-\cos k_y)\mathbb{I}_2,
\label{eq:J_diag}
\end{align}
which exactly reproduces the diagonal part of Eq.~\eqref{eq:J_target_matrix}.

Next, we engineer the off-diagonal structure. The off-diagonal parts of the circuit Laplacian are given by:
\begin{equation}
J_{\mathrm{off}}(\boldsymbol{k})
=
2Y_R
\begin{pmatrix}
0 & -\sin k_x+\sin k_y\\
\sin k_x-\sin k_y & 0
\end{pmatrix}.
\label{eq:J_off_target}
\end{equation}
We choose the operating frequency $\omega_0$ such that
\begin{equation}
Y_C=+iY_R,
\quad
Y_L=-iY_R.
\label{eq:operating_choice}
\end{equation}
Equivalently,
\begin{equation}
\omega_0 C = Y_R = \frac{1}{R},
\quad
\frac{1}{\omega_0 L}=Y_R = \frac{1}{R},
\end{equation}
so that
\begin{equation}
C=\frac{1}{\omega_0 R},
\quad
L=\frac{R}{\omega_0}.
\label{eq:component_values}
\end{equation}

To produce the term $-2Y_R\sin k_x$ in the $AB$ entry, we connect
\begin{equation}
\begin{split}
A_{\boldsymbol{r}}&\longleftrightarrow B_{\boldsymbol{r}+\hat x}
\ \text{with an inductor } (Y_L),\\
A_{\boldsymbol{r}}&\longleftrightarrow B_{\boldsymbol{r}-\hat x}\ \text{with a capacitor } (Y_C).
\end{split}
\label{eq:x_cross_connections}
\end{equation}
This gives
\begin{align}
J_{AB}^{(x)}(\boldsymbol{k})
&=
-Y_L e^{ik_x}-Y_C e^{-ik_x}
\nonumber\\
&=
-(-iY_R)e^{ik_x}-(iY_R)e^{-ik_x}
\nonumber\\
&=
iY_R e^{ik_x}-iY_R e^{-ik_x}
=
-2Y_R\sin k_x,
\label{eq:JAB_x}
\end{align}
while $J_{BA}^{(x)}(\boldsymbol{k})=+2Y_R\sin k_x.$ Hence, the contribution to the off-diagonal part of the Bloch circuit Laplacian coming from bonds in the $x$-direction is given by:
\begin{equation}
J_{\mathrm{off}}^{(x)}(\boldsymbol{k})
=
2Y_R
\begin{pmatrix}
0 & -\sin k_x\\
\sin k_x & 0
\end{pmatrix},
\label{eq:Joff_x}
\end{equation}
which precisely matches the desired structure. 

Note that in order to produce the term $+2Y_R\sin k_y$ in the $AB$ entry, we simply need reverse the capacitor/inductor assignment:
\begin{equation}
A_{\boldsymbol{r}}\longleftrightarrow B_{\boldsymbol{r}+\hat y}
\quad \text{with a capacitor } (Y_C),
\qquad
A_{\boldsymbol{r}}\longleftrightarrow B_{\boldsymbol{r}-\hat y}
\quad \text{with an inductor } (Y_L).
\label{eq:y_cross_connections}
\end{equation}
Then
\begin{align}
J_{AB}^{(y)}(\boldsymbol{k})
&=
-Y_C e^{ik_y}-Y_L e^{-ik_y}
\nonumber\\
&=
-(iY_R)e^{ik_y}-(-iY_R)e^{-ik_y}
\nonumber\\
&=
-iY_R e^{ik_y}+iY_R e^{-ik_y}
=
+2Y_R\sin k_y,
\label{eq:JAB_y}
\end{align}
while
\begin{equation}
J_{BA}^{(y)}(\boldsymbol{k})=-2Y_R\sin k_y.
\label{eq:JBA_y}
\end{equation}
Thus
\begin{equation}
J_{\mathrm{off}}^{(y)}(\boldsymbol{k})
=
2Y_R
\begin{pmatrix}
0 & \sin k_y\\
-\sin k_y & 0
\end{pmatrix}.
\label{eq:Joff_y}
\end{equation}

Adding Eqs.~\eqref{eq:Joff_x} and \eqref{eq:Joff_y} gives
\begin{equation}
J_{\mathrm{off}}(\boldsymbol{k})
=
2Y_R
\begin{pmatrix}
0 & -\sin k_x+\sin k_y\\
\sin k_x-\sin k_y & 0
\end{pmatrix},
\end{equation}
exactly as required.

It is straightforward to see that the two cross-bonds in each direction contribute a net self-admittance $Y_C+Y_L = iY_R-iY_R = 0$.

Thus, the reactive cross-sublattice network does not modify the diagonal part of the Laplacian. The diagonal structure is therefore controlled entirely by the resistor bonds discussed above.

See Fig.~\ref{fig:circuit_diagram} for an illustration of the circuit connections required to realize the desired circuit Laplacian.

\section{Simulation of nH CSR model}
We use the non-Hermitian time-dependent Schr\"odinger equation for the non-Hermitian CSR Hamiltonian to determine the time-evolution of some initial state $\ket{\psi_0}$. Since the dynamics under a non-Hermitian Hamiltonian are non-unitary, when numerically evolving the state, we renormalize the state at every time step. The state at some time $t$ is given by:
\begin{equation}
    \ket{\psi(t)} = \frac{e^{-i\hat{H}t} \ket{\psi_0}}{\|e^{-i\hat{H}t} \ket{\psi_0}\|},
\end{equation}
where $\|\cdot \|$ is the vector norm. 

\begin{figure}
    \centering
    \includegraphics[width=0.6\linewidth]{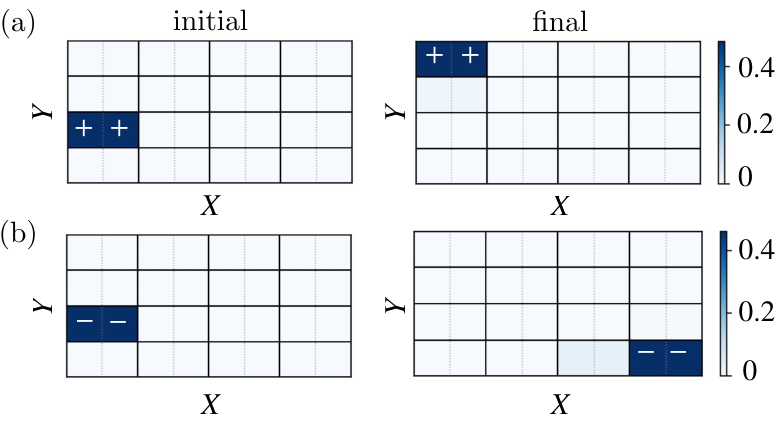}
    \caption{Diffusion simulations of the non-Hermitian CSR model. (a) and (b) show the directional motion of a $(s_x, s_y) = (+,+)$ mode from an arbitrary unit cell towards the top-left $(1,L_y)$ corner, and the $(s_x, s_y) = (-,-)$ mode towards the bottom-right ($L_x,1$) corner, respectively. The indexin g convention used is such that the bottom left site is labeled $(x,y,s) = (1,1, A)$, $x$ runs from left $(1)$ to right $(L_x)$, and $y$ runs from bottom $(1)$ to top $(L_y)$. In this indexing convention, $(x,y)$ are the unit cell coordinates and $s = A,B$ specifies the sublattice. Through these simulations, we observe that different spin eigenmodes localize at different corners of the square lattice, as expected. $L_x = L_y = 4$, in these simulations.}   
    \label{fig:diffusion_simulation}
\end{figure}

Fig.~\ref{fig:diffusion_simulation} demonstrates the corner localization mechanism in the non-Hermitian CSR model on a square lattice with $16$ unit cells and open boundaries. In the simulations, we excite a single pair of nodes (belonging to an arbitrary unit cell) and track its evolution. Fig.~\ref{fig:diffusion_simulation}(a)[(b)] shows the localization of the $(s_x, s_y) = (+,+)$ [$(-,-)$] eigenmode localizing at the $(1, L_y)$ [$(L_x,1)$] corner. We follow an indexing convention where $(x,y,s)$ labels a site on the lattice, where $x,y$ are unit cell coordinates, and $s$ specifies the sublattice. In our convention, the bottom-left unit cell of the square lattice is taken to be $(1,1)$, and $x$ ($y$) increases from left (bottom) to right (top).    

\section{Details of the Impedance Calculation}

The main text shows the comparison of experimentally obtained two-point impedances and theoretically computed ones. The experimental measurement is performed by applying equal and opposite AC voltage inputs (the positive terminal of the second voltage source connected to the negative terminal of the first voltage source) to the two nodes between which we are trying to find the impedance and measuring the current between them. The impedance is then calculated using Ohm's law. On the other hand, the theoretical computation involves the following steps.

We begin by inverting the circuit Laplacian, $G(\omega) \equiv J^{-1}(\omega)$. Note that in the presence of zero eigenvalues of $J$, we define $G(\omega)$ as the inverse of $J(\omega)$ instead. We refer to $G$ as the circuit Green function. To derive an expression for the impedance between nodes $a$ and $b$ in terms of the circuit Green function elements, we consider the following setting. Suppose that we inject a current $+I$ at node $a$ and extract $-I$ from node $b$. The two-point impedance between nodes $a$ and $b$ is defined as:
\begin{equation}
    Z_{ab}(\omega) = \frac{V_a - V_b}{I},
\end{equation}
where $V_a - V_b$ is the potential difference between nodes $a$ and $b$. In the above equation, we have suppressed the explicit dependence on $\omega$ on the right-hand side. Let $\bm V$ be the column vector consisting of the voltages at the nodes of the circuit, and $\bm I$ be the column vector of currents entering each node. We know that the relation between $\bm V$ and $\bm I$ is given by:
\begin{equation}
    \bm I = J \bm V \implies \bm V = G \bm I.
\end{equation}
Let $\bm e_i$ be the column vector containing zeros everywhere except the $i$th element; we can write the two-point impedance between $a$ and $b$ as follows:
\begin{equation}
\begin{split}
    Z_{ab}(\omega) &= \frac{(\bm e_a - \bm e_b)^T \bm V(\omega)}{I} \\
    &= \frac{(\bm e_a - \bm e_b)^T G(\omega) \bm I(\omega)}{I} \\
     &= \frac{(\bm e_a - \bm e_b)^T G(\omega) (\bm e_a - \bm e_b) I}{I} = (\bm e_a - \bm e_b)^T G (\bm e_a - \bm e_b)\\
     &= G_{aa}(\omega) - G_{ab}(\omega) - G_{ba}(\omega) + G_{bb}(\omega). 
\end{split}
\end{equation}
Fig.~\ref{fig:theo_vs_exp_impedance} shows the theoretical and experimental impedance matrices.

\section{Generalized CSR Model}
\label{sec:generalized_csr_model}

The commuting-spin Rashba (CSR) construction can be generalized into a programmable spatial demultiplexer. The central idea is that the mixed charge--spin response of the underlying CSR model is reflected in a reciprocal non-Hermitian skin effect whose direction depends on the internal spin configuration. By choosing the routing directions appropriately, different spin components of a local pattern written into the central unit cell can be separated at the boundary. In Sec.~\ref{sec:pattern_recognition}, we present a numerical simulation of a topolectrical circuit that uses this spatial separation for pattern recognition.

We define the generalized CSR model on a square Bravais lattice, although the construction extends directly to other Bravais lattices. We associate each of the $N_s$ internal channels with a lattice vector $\bd_a$, which we call its ``routing vector.'' Each channel can be empty or carry a spin $s_a=\pm1$. The operator $S_a$ has eigenvalue zero on the empty state and eigenvalues $\pm1$ on the two occupied states. Thus, $n_a=S_a^2$ projects onto the occupied states of channel $a$. The operators $\{S_a\}$ commute with one another. The generalized non-Hermitian CSR Hamiltonian is given by
\begin{equation}
    H(\bk)=\sum_{a=1}^{N_s}
    \left[
        -\lambda_a S_a\sin(\bd_a\cdot\bk)
        +i\gamma_a\bigl(1-\cos(\bd_a\cdot\bk)\bigr)n_a
    \right],
    \label{eq:gCSR}
\end{equation}
where we take $\lambda_a,\gamma_a>0$. The first term is the commuting-spin generalization of the Rashba spin-orbit coupling, while the second term is an imaginary mass that acts whenever channel $a$ is occupied.

When every channel is occupied, the internal Hilbert space per unit cell is $2^{N_s}$-dimensional and $n_a$ acts as the identity for every $a$. A convenient representation in this sector is
$S_a=\mathbb{I}_2^{\otimes(a-1)}\otimes\sigma_y\otimes
\mathbb{I}_2^{\otimes(N_s-a)}$, where $\sigma_y$ is the $y$ Pauli matrix.
For the clock construction below, we work in the single-excitation sector,
$\sum_a n_a=1$. This sector has $2N_s$ basis states $\ket{a,s}$, where $a$ labels the occupied channel and $s=\pm1$ its spin. In particular, $S_b\ket{a,s}=\delta_{ab}s\ket{a,s}$.

To understand the role of the routing vectors, consider a simultaneous eigenstate $\ket{\bk;\boldsymbol{s}}$ of the commuting spin operators, with $\boldsymbol{s}=(s_1,\ldots,s_{N_s})$. Its energy is
\begin{equation}
    E_{\boldsymbol{s}}(\bk)=\sum_{a=1}^{N_s}
    \left[
        -s_a\lambda_a\sin(\bd_a\cdot\bk)
        +i s_a^2\gamma_a\bigl(1-\cos(\bd_a\cdot\bk)\bigr)
    \right].
\end{equation}
Under time evolution, each bulk momentum component acquires an amplitude factor $e^{t\,\mathrm{Im}\,E_{\boldsymbol{s}}(\bk)}$. For $\gamma_a>0$, the contribution of each occupied channel to $\mathrm{Im}\,E_{\boldsymbol{s}}$ is largest when $\bd_a\cdot\bk=\pi\bmod 2\pi$. For the routing vectors used in the demonstration below, $d_{a,x}+d_{a,y}$ is odd for every $a$, implying that ${\rm M}=(\pi,\pi)$ satisfies this condition for all channels. Expanding the real part of the energy about $\bk=M+\bq$ gives the group velocity
\begin{equation}
    \boldsymbol{v}_{\boldsymbol{s}}(M)
    =\left.\nabla_{\bk}\mathrm{Re}\,E_{\boldsymbol{s}}(\bk)\right|_{\bk=M}
    =\sum_{a=1}^{N_s}s_a\lambda_a\bd_a .
\end{equation}
Thus, the joint spin configuration determines the drift through a vector sum. For a clock state $\ket{a,s}$, only channel $a$ contributes, and the velocity reduces to $s\lambda_a\bd_a$. This velocity is the same along the entire line $\bd_a\cdot\bk=\pi\bmod 2\pi$ containing $M$. Under open boundary conditions, the two spin states of channel $a$ therefore accumulate at opposite edges of the clock, with $\ket{a,+}$ routed along $+\bd_a$ and $\ket{a,-}$ along $-\bd_a$.

Finally, the generalized CSR Hamiltonian remains reciprocal. In the basis where $S_a$ acts as $\sigma_y$ on the occupied doublet and vanishes on the empty state, $S_a^T=-S_a$ and $n_a^T=n_a$. Together with the odd and even momentum dependence of the sine and cosine terms, respectively, these relations give $H(\bk)=H^T(-\bk)$.

\subsection*{Realization of the generalized CSR model in a topolectrical circuit}

Below, we describe the construction of a topolectrical circuit realizing the generalized CSR model [Eq.~\eqref{eq:gCSR}] in its single-excitation sector. For concreteness, we set $N_s=6$. Each unit cell then has twelve internal basis states $\ket{a,s}$, where $a=1,\ldots,6$ labels the occupied channel and $s=\pm1$ is its spin eigenvalue.

In the following construction, a spatial unit cell is labeled by $\br=(x,y)\in\mathbb{Z}^2$, and the six channels are represented by six pairs of sublattice nodes, $(A_1,B_1),\ldots,(A_6,B_6)$.

Each pair $a$ in cell $\br$ couples to the same pair in cells $\br\pm\bd_a$, where $\bd_a$ is its routing vector.

Within each pair, we use the ordered node basis $(A_a,B_a)$, in which the spin operator is simply $\sigma_y$. The two spin eigenstates are $\ket{a,\pm}=(\ket{A_a}\pm i\ket{B_a})/\sqrt{2}$. In the full twelve-dimensional space, $S_a$ acts as $\sigma_y$ on pair $a$ and vanishes on the other five pairs. Thus, $n_a=S_a^2$ projects onto the two-dimensional subspace spanned by $\ket{A_a}$ and $\ket{B_a}$.

We choose the six routing vectors so that the two spin eigenstates of each pair propagate toward opposite positions on the clock. With the sign convention of Eq.~\eqref{eq:gCSR}, the state $\ket{a,+}$ propagates along $+\bd_a$, while $\ket{a,-}$ propagates along $-\bd_a$. The corresponding clock positions are given in Table~\eqref{eq:clock_direction_table}.
\begin{equation}
\begin{array}{c|c|c|c}
\hline
    a & \bd_a & s=+1 & s=-1 \\ \hline
    1 & (1,2)  & 1 & 7  \\
    2 & (2,1)  & 2 & 8  \\
    3 & (1,0)  & 3 & 9  \\
    4 & (2,-1) & 4 & 10 \\
    5 & (1,-2) & 5 & 11 \\
    6 & (0,-1) & 6 & 12 \\
\hline
\end{array}
\label{eq:clock_direction_table}
\end{equation}
For example, pair $a=3$ has a routing vector $\bd_3=(1,0)$. An excitation prepared in $\ket{3,+}$ at the central unit cell propagates to the 3~o'clock edge of the sample, while an excitation prepared in $\ket{3,-}$ propagates to the 9~o'clock edge.

\subsubsection*{Tight-binding form}

To obtain the position-space tight-binding form of the generalized CSR Hamiltonian in the single-excitation sector, we Fourier transform each channel of Eq.~\eqref{eq:gCSR} using the convention
\begin{equation}
    H(\bk) = \sum_{\boldsymbol\delta} T_{\boldsymbol\delta}e^{-i\bk\cdot\boldsymbol\delta},
    \label{eq:fourier_convention_generalized_csr}
\end{equation}
where $T_{\boldsymbol\delta}$ is the hopping matrix from cell $\br$ to cell $\br+\boldsymbol\delta$. For pair $a$, we define $\theta_a=\bd_a\cdot\bk$. Within this pair, $S_a$ acts as $\sigma_y$ and $n_a$ acts as the identity, so the block Hamiltonian is
\begin{equation}
    H_a(\bk)
    =
    -\lambda_a\sigma_y\sin\theta_a
    +i\gamma_a(1-\cos\theta_a)\mathbb{I}_2 .
\end{equation}
Reading off the coefficients of $e^{-i\theta_a}$, $e^{+i\theta_a}$, and the constant term gives the position-space blocks
\begin{align}
    T^{(a)}_{+\bd_a}
    &=
    -\frac{i}{2}
    \left(\gamma_a\mathbb{I}_2+\lambda_a\sigma_y\right),
    \label{eq:T_plus_reciprocal_csr}
    \\
    T^{(a)}_{-\bd_a}
    &=
    -\frac{i}{2}
    \left(\gamma_a\mathbb{I}_2-\lambda_a\sigma_y\right),
    \label{eq:T_minus_reciprocal_csr}
    \\
    T^{(a)}_{\mathbf 0} &= +i\gamma_a\mathbb{I}_2.
    \label{eq:T_onsite_reciprocal_csr}
\end{align}
Since $\sigma_y^T=-\sigma_y$, the hopping blocks satisfy the position-space reciprocity condition $\bigl(T^{(a)}_{+\bd_a}\bigr)^T=T^{(a)}_{-\bd_a}$.
Their realization with passive circuit elements is given below.

The open-boundary Hamiltonian is obtained by retaining the onsite term in every cell and keeping only hoppings whose endpoints lie inside the sample. If $\Omega\subset\mathbb{Z}^2$ is the set of unit cells in the sample, then
\begin{align}
    H_{\Omega}
    &=
    \sum_{\br\in\Omega}\sum_{a=1}^6 c_{\br,a}^\dagger \left(+i\gamma_a\mathbb{I}_2\right) c_{\br,a} +
    \sum_{\br\in\Omega}\sum_{a=1}^6 \chi_\Omega(\br+\bd_a)\, c_{\br+\bd_a,a}^\dagger T^{(a)}_{+\bd_a} c_{\br,a}
    \nonumber\\
    &\quad+ \sum_{\br\in\Omega}\sum_{a=1}^6 \chi_\Omega(\br-\bd_a)\, c_{\br-\bd_a,a}^\dagger T^{(a)}_{-\bd_a} c_{\br,a}.
    \label{eq:finite_obc_csr_router}
\end{align}
Here $c_{\br,a}=(c_{\br,A_a},c_{\br,B_a})^T$ is the two-component column of annihilation operators for pair $a$ in cell $\br$, and $\chi_\Omega$ is the indicator function of the sample,
\begin{equation}
    \chi_\Omega(\br)
    =
    \begin{cases}
        1, & \br\in\Omega,\\
        0, & \br\notin\Omega.
    \end{cases}
\end{equation}

To make the clock geometry explicit, we take $\Omega$ to be a dodecagonal cut of the square lattice,
\begin{equation}
    \Omega_R
    =
    \left\{
    \br\in\mathbb{Z}^2 :
    |\boldsymbol{\hat{d}}_j\cdot\br|\leq R
    \quad\text{for all }j=1,\ldots,6
    \right\},
    \label{eq:twelve_edge_cut}
\end{equation}
where $\boldsymbol{\hat{d}}_j$ is the unit vector along $\bd_j$, and $R$ is the perpendicular distance from the center of the dodecagon to each side. The two edges with outward normals $\pm\boldsymbol{\hat{d}}_a$ correspond to the two clock positions assigned to pair $a$.

\begin{figure}
    \centering
    \includegraphics[width=\linewidth]{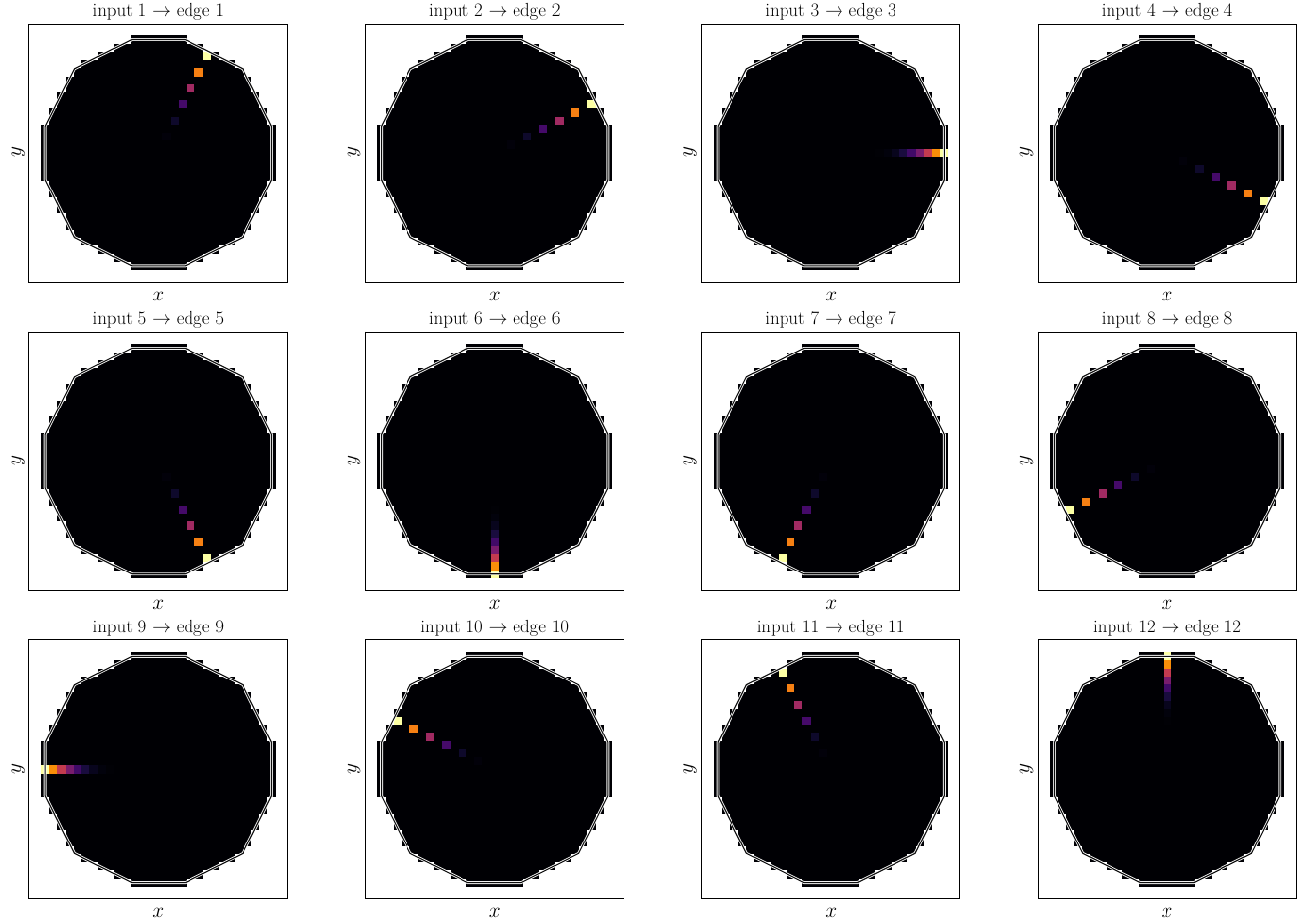}
    \caption{Spin-dependent routing under the generalized CSR Hamiltonian for $N_s=6$. Each panel shows the normalized final wave-packet amplitude per unit cell after one of the twelve spin states $\ket{a,\pm}$ is launched from the central unit cell. The two spin states of each pair accumulate at opposite clock edges.}
    \label{fig:gCSR_final_states}
\end{figure}

\begin{figure}
    \centering
    \includegraphics[width=0.8\linewidth]{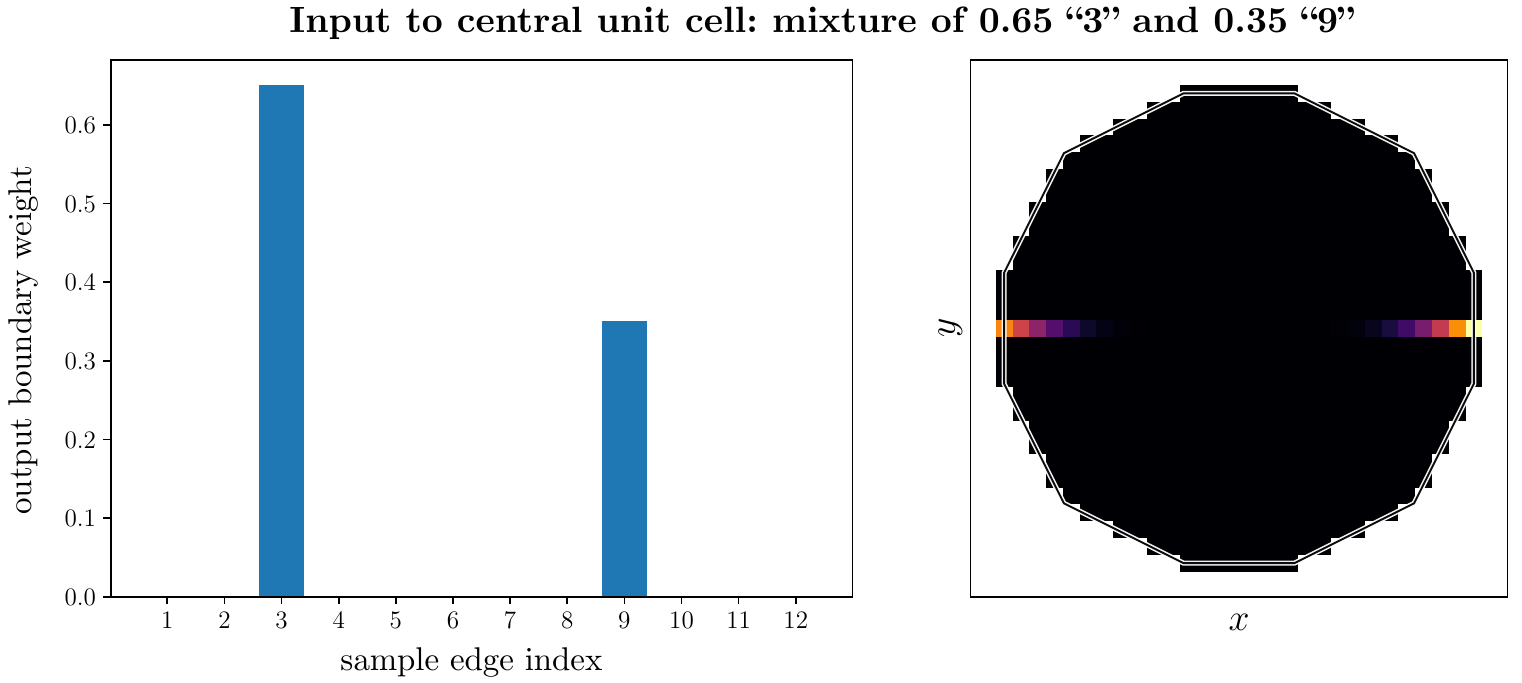}
    \caption{Time evolution of a superposition of $\ket{3,+}$ and $\ket{3,-}$ launched from the central unit cell with initial weights of $65\%$ and $35\%$, respectively. The two components accumulate at the 3 and 9~o'clock edges. The bars show the fraction of the total boundary-layer weight at each edge, and the spatial map shows the normalized final wave-packet amplitude per unit cell.}
    \label{fig:superposition_result}
\end{figure}

Figure~\ref{fig:gCSR_final_states} shows the final wave-packet amplitude for each of the twelve spin states launched from the central unit cell. For each pair $a$, the two spin states accumulate at opposite edges of the dodecagon, in agreement with Eq.~\eqref{eq:clock_direction_table}. Figure~\ref{fig:superposition_result} shows the corresponding evolution for a superposition of $\ket{3,+}$ and $\ket{3,-}$ with initial weights of $65\%$ and $35\%$, respectively. The two components propagate toward the 3 and 9~o'clock edges. Since inversion about the central cell relates their spatial profiles, the two components acquire the same overall amplification, and their relative weights are preserved in the normalized final state.

\subsubsection*{Circuit realization of the reciprocal router}

At a fixed operating frequency $\omega_0$, the circuit obeys $I=J(\omega_0)V$. We identify the circuit Laplacian with the open-boundary Hamiltonian through $J(\omega_0)=-iY_\ast H_\Omega$, where $Y_\ast>0$ sets the admittance scale. For one node pair $a$, the intercell blocks of the Laplacian are
\begin{align}
    J^{(a)}_{+\bd_a}
    &=
    -iY_\ast T^{(a)}_{+\bd_a}
    =
    -\frac{Y_\ast}{2}
    \left(\gamma_a\mathbb{I}_2+\lambda_a\sigma_y\right),
    \label{eq:A_plus_block}
    \\
    J^{(a)}_{-\bd_a}
    &=
    -iY_\ast T^{(a)}_{-\bd_a}
    =
    -\frac{Y_\ast}{2}
    \left(\gamma_a\mathbb{I}_2-\lambda_a\sigma_y\right).
    \label{eq:A_minus_block}
\end{align}
In the ordered node basis $(A_a,B_a)$, these blocks take the form
\begin{equation}
    J^{(a)}_{+\bd_a}
    =
    \frac{Y_\ast}{2}
    \begin{pmatrix}
        -\gamma_a & +i\lambda_a\\
        -i\lambda_a & -\gamma_a
    \end{pmatrix},
    \qquad
    J^{(a)}_{-\bd_a}
    =
    \frac{Y_\ast}{2}
    \begin{pmatrix}
        -\gamma_a & -i\lambda_a\\
        +i\lambda_a & -\gamma_a
    \end{pmatrix}.
    \label{eq:explicit_generator_blocks}
\end{equation}
The onsite block is $J^{(a)}_{\mathbf 0}=Y_\ast\gamma_a\mathbb{I}_2$.

Now consider two cells $\br$ and $\br'=\br+\bd_a$, and suppress the pair index $a$ on the node labels. The voltages in cell $\br$ contribute to the currents in cell $\br'$ through the off-diagonal entries of $J^{(a)}_{+\bd_a}$ and its like-node intercell entries. Together, these intercell contributions are
\begin{align}
    \Delta I_{A,\br'}
    &=\frac{Y_\ast}{2}
    \left(-\gamma_a V_{A,\br}+i\lambda_a V_{B,\br}\right),\\
    \Delta I_{B,\br'}
    &=\frac{Y_\ast}{2}
    \left(-i\lambda_a V_{A,\br}-\gamma_a V_{B,\br}\right).
\end{align}
Similarly, the voltages in cell $\br'$ contribute to the currents in cell $\br$ through $J^{(a)}_{-\bd_a}=(J^{(a)}_{+\bd_a})^T$, giving
\begin{align}
    \Delta I_{A,\br}
    &=\frac{Y_\ast}{2}
    \left(-\gamma_a V_{A,\br'}-i\lambda_a V_{B,\br'}\right),\\
    \Delta I_{B,\br}
    &=\frac{Y_\ast}{2}
    \left(+i\lambda_a V_{A,\br'}-\gamma_a V_{B,\br'}\right).
\end{align}

A branch of admittance $Y(\omega_0)$ between two nodes contributes $-Y(\omega_0)$ to their off-diagonal Laplacian entries and $+Y(\omega_0)$ to each of their diagonal entries. For example, the coefficient of $V_{A,\br}$ in $\Delta I_{B,\br'}$ is $-iY_\ast\lambda_a/2$, so the physical branch from $A_{\br}$ to $B_{\br'}$ has admittance $+iY_\ast\lambda_a/2$. With the $e^{i\omega t}$ convention, this branch is a capacitor. For $\gamma_a,\lambda_a>0$, the complete set of connections between the two cells is
\begin{equation}
\begin{array}{c|c|c}
\hline
    \text{connected nodes} & \text{admittance at }\omega_0
    & \text{component and value} \\ \hline
    A_{\br}\leftrightarrow A_{\br'}
    & Y_\ast\gamma_a/2
    & \text{resistor } R_a=2/(Y_\ast\gamma_a) \\[1mm]
    B_{\br}\leftrightarrow B_{\br'}
    & Y_\ast\gamma_a/2
    & \text{resistor } R_a=2/(Y_\ast\gamma_a) \\[1mm]
    A_{\br}\leftrightarrow B_{\br'}
    & +iY_\ast\lambda_a/2
    & \text{capacitor } C_a=Y_\ast\lambda_a/(2\omega_0) \\[1mm]
    B_{\br}\leftrightarrow A_{\br'}
    & -iY_\ast\lambda_a/2
    & \text{inductor } L_a=2/(\omega_0Y_\ast\lambda_a) \\ \hline
\end{array}
\label{eq:component_mapping_table}
\end{equation}

In the bulk, each node is connected to two resistors, one capacitor, and one inductor. The two resistors give a total conductance $Y_\ast\gamma_a$, while the capacitor and inductor admittances cancel at $\omega_0$. The resulting diagonal entry is therefore $Y_\ast\gamma_a$, as required by the onsite term in Eq.~\eqref{eq:finite_obc_csr_router}.

At an open boundary, some of these links are missing. To preserve the same onsite term, we connect each boundary node $n$ in pair $a$ to ground through an admittance
\begin{equation}
    Y_{\rm g}(n)
    =
    Y_\ast\gamma_a
    -
    \sum_{\ell\in\mathcal{L}(n)}Y_\ell(\omega_0),
    \label{eq:boundary_ground_compensation}
\end{equation}
where $\mathcal{L}(n)$ includes all intercell resistors, capacitors, and inductors that remain connected to $n$. Equivalently, for each missing branch, we connect an identical component from its surviving endpoint to ground. For example, if the neighbor at $\br+\bd_a$ is missing, node $A_{\br}$ requires a resistor $R_a$ and a capacitor $C_a$ in parallel to ground, while node $B_{\br}$ requires a resistor $R_a$ and an inductor $L_a$ in parallel to ground.

To equalize the propagation speeds of the different spin sectors, we choose
\begin{equation}
    \gamma_a=\frac{\gamma_0}{|\bd_a|},
    \qquad
    \lambda_a=\eta\gamma_a,
    \qquad
    \gamma_0>0,\quad 0<\eta<1.
    \label{eq:equal_speed_choice}
\end{equation}
Then $|\boldsymbol{v}_{a,\pm}|=\lambda_a|\bd_a|=\eta\gamma_0$ is independent of $a$. The parameter $\eta$ controls the hopping asymmetry within each spin sector. For $\eta$ close to unity, the ratio of the weaker to the stronger hopping magnitude is
\begin{equation}
    \frac{\gamma_a-\lambda_a}{\gamma_a+\lambda_a}
    =
    \frac{1-\eta}{1+\eta}
    \ll 1.
\end{equation}
In this regime, the two spin states of each pair exhibit strong skin localization at opposite clock edges.

\section{Pattern Recognition}
\label{sec:pattern_recognition}

Here, we demonstrate how the generalized CSR architecture can be used for pattern recognition. Our goal is to construct a topolectrical circuit that distinguishes features in a voltage pattern applied to the central unit cell by directing their responses toward different corners of the sample. For concreteness, we consider a square sample and take the four features in the input image to be a horizontal line ($H$), a vertical line ($V$), and diagonals at $+45^\circ$ ($D_+$) and $-45^\circ$ ($D_-$) to the horizontal. The image coordinate $u$ increases to the right and $v$ increases upward.

Each unit cell contains an $M\times M$ array of image pixels, with two sublattice nodes $A_{u,v}$ and $B_{u,v}$ per pixel, giving $2M^2$ nodes in total. The four feature projectors act on the $M^2$-dimensional pixel space. We use a discrete Fourier basis for the image coordinates $u,v\in\{0,\ldots,M-1\}$. Writing $p=(u,v)$, $q=(u',v')$, $\Delta u=u-u'$, and $\Delta v=v-v'$, the projectors are
\begin{align}
    (\Pi_H)_{p,q}
    &= \frac{2}{M^2}\sum_{n=1}^{n_\ast}
       \cos\left(\frac{2\pi n}{M}\Delta v\right),\\
    (\Pi_V)_{p,q}
    &= \frac{2}{M^2}\sum_{n=1}^{n_\ast}
       \cos\left(\frac{2\pi n}{M}\Delta u\right),\\
    (\Pi_{D_+})_{p,q}
    &= \frac{2}{M^2}\sum_{n=1}^{n_\ast}
       \cos\left[\frac{2\pi n}{M}(\Delta u-\Delta v)\right],\\
    (\Pi_{D_-})_{p,q}
    &= \frac{2}{M^2}\sum_{n=1}^{n_\ast}
       \cos\left[\frac{2\pi n}{M}(\Delta u+\Delta v)\right].
\end{align}
Here $n_\ast$ sets the number of positive Fourier harmonics retained for each orientation, with each cosine accounting for the pair $\pm n$. For $1\leq n_\ast\leq\lfloor(M-1)/2\rfloor$, the four projectors have mutually orthogonal ranges. The signs in the diagonal kernels follow from the image geometry. A rising line lies along $u-v=\mathrm{const.}$, whereas a falling line lies along $u+v=\mathrm{const.}$ All four sums omit the uniform Fourier mode, which carries no information about line orientation.

We define two commuting spin operators $S_X=M_X\otimes\sigma_y$ and $S_Y=M_Y\otimes\sigma_y$, where $\sigma_y$ acts on the ordered sublattice basis $(A,B)$ and
\begin{equation}
\begin{split}
    M_X &= \Pi_H+\Pi_V-\Pi_{D_+}-\Pi_{D_-},\\
    M_Y &= -\Pi_H+\Pi_V+\Pi_{D_+}-\Pi_{D_-}.
\end{split}
\label{eq:M_def}
\end{equation}
Let the projector onto the subspace of the above features be $P_{\mathrm{feat}}=\Pi_H+\Pi_V+\Pi_{D_+}+\Pi_{D_-}$. Orthogonality of the projectors gives $[S_X,S_Y]=0$ and $S_X^2=S_Y^2=P_{\mathrm{feat}}\otimes\mathbb{I}_2$. Thus, both spin operators square to the identity when restricted to the feature space and vanish on its orthogonal complement. We denote the projector onto this complement by $P_\perp=(\mathbb{I}_{M^2}-P_{\mathrm{feat}})\otimes\mathbb{I}_2$.

The Hamiltonian used for the pattern-recognition circuit is
\begin{equation}
    H(\bk)
    =t_x\sin k_x\,S_Y-t_y\sin k_y\,S_X
    +i\bigl(\gamma_0-\gamma_x\cos k_x-\gamma_y\cos k_y\bigr)\mathbb{I}
    +i\eta_\perp P_\perp ,
\end{equation}
where $\mathbb{I}=\mathbb{I}_{2M^2}$ and $t_x,t_y,\gamma_x,\gamma_y>0$. The scalar imaginary term acts on all nodes. In the simulations, we include the additional onsite term $i\eta_\perp P_\perp$ to suppress the steady-state voltage response of image components outside the four feature sectors, including the uniform component of a line image. To select the $+1$ eigenstate of $\sigma_y$, we drive the two sublattices of the central cell in quadrature, with source voltages $V_B^{\rm src}(u,v)=iV_A^{\rm src}(u,v)$. For this choice of drive, the spin eigenvalues in Eq.~\eqref{eq:M_def} assign each projected feature to the corner listed below.
\begin{equation*}
\begin{array}{c|c|c}
\hline
    \text{feature} & (s_X,s_Y) & \text{output corner}\\ \hline
    H   & (+1,-1) & \text{upper right}\\
    V   & (+1,+1) & \text{upper left}\\
    D_+ & (-1,+1) & \text{lower left}\\
    D_- & (-1,-1) & \text{lower right}\\
\hline
\end{array}
\end{equation*}
These directions can be read from the bulk dispersion of each feature sector. For $\gamma_x,\gamma_y>0$, its imaginary part is maximal at $\bk=(\pi,\pi)$, where the group velocity of a feature with spin eigenvalues $(s_X,s_Y)$ is $(-t_xs_Y,t_ys_X)$. For example, the component selected by $\Pi_H$ has velocity $(t_x,t_y)$, pointing toward the upper right.

At the operating frequency $\omega_0$, the circuit Laplacian is $J(\bk)=-iY_\ast H(\bk)$, where $Y_\ast>0$ sets the admittance scale. This gives
\begin{equation}
    J(\bk)=Y_\ast\left[
        \bigl(\gamma_0-\gamma_x\cos k_x-\gamma_y\cos k_y\bigr)\mathbb{I}
        -it_x\sin k_x\,S_Y+it_y\sin k_y\,S_X+\eta_\perp P_\perp
    \right].
\end{equation}
We use $J(\bk)=\sum_{\boldsymbol\delta}J_{\boldsymbol\delta}e^{-i\bk\cdot\boldsymbol\delta}$, so $J_{\boldsymbol\delta}$ maps voltages in cell $\br$ to current contributions in cell $\br+\boldsymbol\delta$. The intercell blocks are
\begin{equation}
\begin{split}
    J_{+\hat{x}}&=\tfrac{Y_\ast}{2}(-\gamma_x\mathbb{I}+t_xS_Y),
    \qquad J_{-\hat{x}}=\tfrac{Y_\ast}{2}(-\gamma_x\mathbb{I}-t_xS_Y),\\
    J_{+\hat{y}}&=\tfrac{Y_\ast}{2}(-\gamma_y\mathbb{I}-t_yS_X),
    \qquad J_{-\hat{y}}=\tfrac{Y_\ast}{2}(-\gamma_y\mathbb{I}+t_yS_X).
\end{split}
\label{eq:pattern_rec_laplacian}
\end{equation}
The onsite block is $J_{\mathbf{0}}=Y_\ast(\gamma_0\mathbb{I}+\eta_\perp P_\perp)$. Since $M_X$ and $M_Y$ are real symmetric and $\sigma_y^T=-\sigma_y$, the intercell blocks satisfy $J_{+\hat{x}}^T=J_{-\hat{x}}$ and $J_{+\hat{y}}^T=J_{-\hat{y}}$. The onsite block is also symmetric, so the full Laplacian is reciprocal.

Equation~\eqref{eq:pattern_rec_laplacian} also shows how the directional bias arises in the steady-state circuit. In the horizontal sector, the coupling magnitude from a cell to its right neighbor is $Y_\ast(\gamma_x+t_x)/2$, while that to its left neighbor is $Y_\ast|\gamma_x-t_x|/2$. Likewise, the upward and downward coupling magnitudes are $Y_\ast(\gamma_y+t_y)/2$ and $Y_\ast|\gamma_y-t_y|/2$, respectively. The stronger couplings point to the right and upward. Substituting the other three pairs of spin eigenvalues gives the other three output directions.

\begin{figure}[t!]
    \centering
    \includegraphics[width=0.5\linewidth]{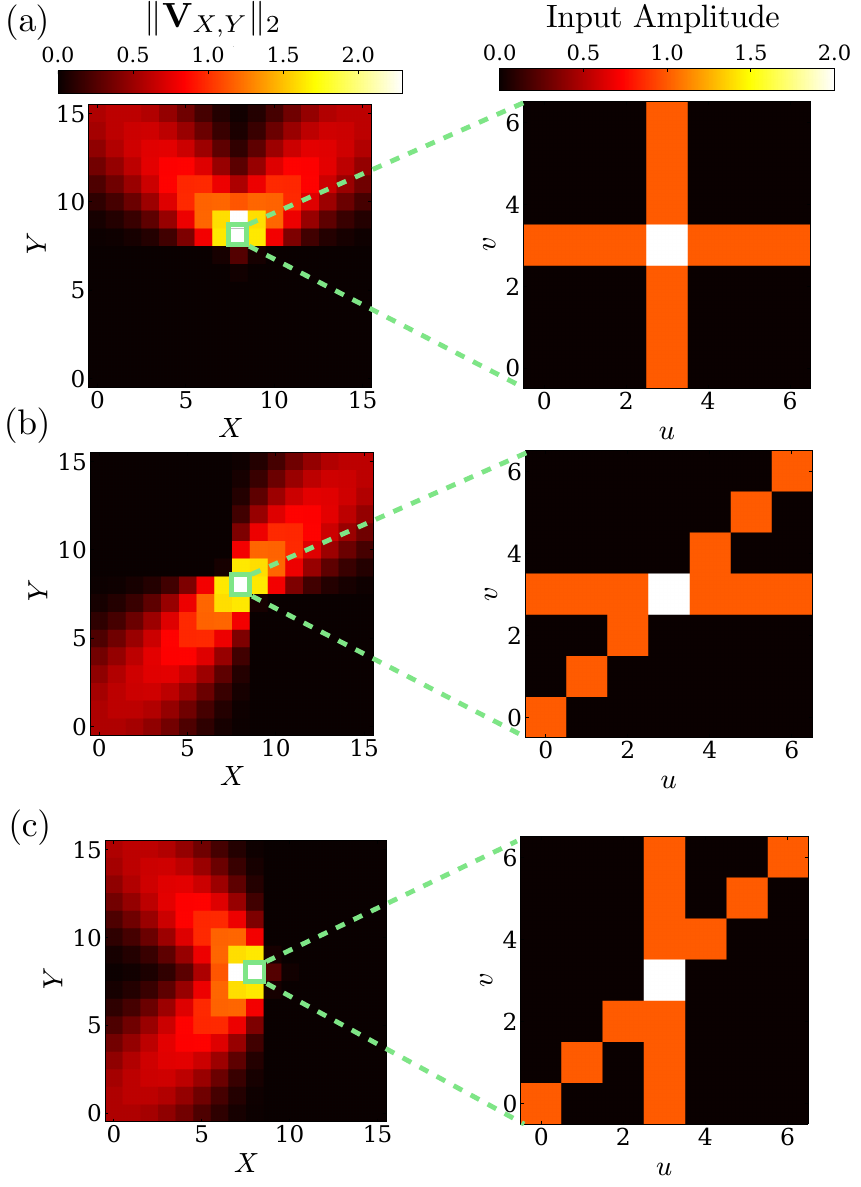}
    \caption{\textbf{Pattern recognition by the generalized commuting-spin Rashba circuit.}
    Each row shows the source voltage pattern $V_A^{\rm src}/V_0$ applied to the central unit cell (right) and the corresponding steady-state circuit response (left). Each input is the sum of two one-pixel-wide lines of unit amplitude, giving amplitude $2$ at their intersection.
    (a) The $H+V$ input produces responses toward the two upper corners.
    (b) The $H+D_+$ input produces responses toward the upper-right and lower-left corners.
    (c) The $V+D_+$ input produces responses toward the two left corners.
    Here $D_+$ denotes the positive-slope diagonal in the input image. The left panels show $\|\mathbf{V}_{X,Y}\|_2/V_0$, where $\|\mathbf{V}_{X,Y}\|_2=[\sum_{u,v}\sum_{\alpha\in\{A,B\}}|V_{X,Y;u,v,\alpha}|^2]^{1/2}$ is the Euclidean norm of the node voltages in physical unit cell $(X,Y)$. The green dashed lines connect the masked central cell to its enlarged input image.}
    \label{fig:pattern_recognition}
\end{figure}

Next, we specify the physical connections that realize the intercell blocks in Eq.~\eqref{eq:pattern_rec_laplacian}. For each pixel $p$ and each direction $j=x,y$ with unit vector $\hat{\mathbf e}_j$, we connect $A_p(\br)$ to $A_p(\br+\hat{\mathbf e}_j)$ and $B_p(\br)$ to $B_p(\br+\hat{\mathbf e}_j)$ by resistors of conductance $G_j=Y_\ast\gamma_j/2$. A physical branch of admittance $Y$ contributes $-Y$ to the corresponding off-diagonal entries of $J$. The required admittances for the branches between opposite sublattices are therefore
\begin{equation*}
\begin{array}{c|c}
\hline
    \text{connected nodes} & \text{branch admittance at }\omega_0\\ \hline
    A_p(\br)\leftrightarrow B_q(\br+\hat{x}) & -iY_\ast t_x(M_Y)_{p,q}/2\\
    B_p(\br)\leftrightarrow A_q(\br+\hat{x}) & +iY_\ast t_x(M_Y)_{p,q}/2\\
    A_p(\br)\leftrightarrow B_q(\br+\hat{y}) & +iY_\ast t_y(M_X)_{p,q}/2\\
    B_p(\br)\leftrightarrow A_q(\br+\hat{y}) & -iY_\ast t_y(M_X)_{p,q}/2\\
\hline
\end{array}
\end{equation*}
Using the $e^{i\omega t}$ convention, a branch of admittance $ib$ is a capacitor of capacitance $C=b/\omega_0$ for $b>0$ and an inductor of inductance $L=1/(\omega_0|b|)$ for $b<0$. A zero matrix element requires no branch.

These intercell connections also contribute to the onsite block. Because the rows of $M_X$ and $M_Y$ sum to zero, the reactive admittances from a node to each neighboring cell cancel. In the bulk, the two horizontal and two vertical resistors therefore contribute $Y_\ast(\gamma_x+\gamma_y)$ to each diagonal entry. To realize the scalar onsite term, we ground each bulk node through a shunt conductance $Y_\ast(\gamma_0-\gamma_x-\gamma_y)$, with $\gamma_0\geq\gamma_x+\gamma_y$. At the boundaries, we retain this shunt and replace each missing resistive link with an identical resistor to ground.

For the image templates considered here (such as $H$, $V$, etc.), the only component outside the four feature sectors is the average pixel voltage. We can couple a resistor to this average using a single auxiliary node for each sublattice ($A$ or $B$). Specifically, for the 49 $A$ nodes in a cell, we connect each node to a common auxiliary node $h$ via a capacitor $C$ and to ground via an inductor $L$. We tune $L$ and $C$ to resonate at the operating frequency ($\omega_0^2LC=1$) and ground $h$ through a resistor $R_h$ in parallel with an inductor $L/49$.

To see how this works, consider an image with a zero average. The currents arriving at $h$ from the 49 pixels sum to zero, leaving $V_h=0$. Each pixel then sees a capacitor and an inductor to ground whose admittances cancel at $\omega_0$, so the projected line features draw no current through the added circuit. For an image with a nonzero average $\overline V_A$, setting $\omega_0 C=g$ and $R_h=1/(49g)$ (with $g=Y_\ast\eta_\perp>0$) yields $V_h=i\overline V_A$. The additional current drawn from each pixel is then $-i\omega_0 C V_h=g\overline V_A$, as required. The same construction applies independently to the $B$ nodes.

To probe the pattern-recognition response, we consider a $16\times16$ sample with open boundaries and a $7\times7$ pixel array in each cell. Retaining all three positive harmonics for each orientation ($n_\ast=3$), we set $t_x=t_y=\gamma_x=\gamma_y=1$, $\gamma_0=2.015$, and $\eta_\perp=3$. With these parameters, the bulk shunt conductance is $0.015Y_\ast$, with an additional $0.5Y_\ast$ for each missing resistor at the boundary.

We apply the input image to the cell at $(X,Y)=(8,8)$, with coordinates indexed from $0$ to $15$. For an image with pixel amplitudes $f_{u,v}$, we set $V_A^{\rm src}(u,v)=V_0 f_{u,v}$ and $V_B^{\rm src}(u,v)=iV_0 f_{u,v}$, where $V_0$ is the voltage unit. To make the simulation more experimentally realistic, each node in the driven cell is connected to its source through a finite conductance $G_{\rm d}=30Y_\ast$, rather than an ideal voltage source ($G_{\rm d}\to\infty$). The current entering each driven node is therefore $G_{\rm d}(V^{\rm src}-V)$, where $V$ is the steady-state node voltage, while no external current is injected into any other cell. When the input contains two lines, their voltage responses superpose linearly, producing signals toward both corresponding corners as shown in Fig.~\ref{fig:pattern_recognition}.

\bibliography{refs}{}